\documentclass{article}

\usepackage{preprint_sc}
\usepackage{amsmath, amsthm, amssymb, amsfonts}
\usepackage[utf8]{inputenc} 
\usepackage[T1]{fontenc}    
\usepackage{hyperref}       
\usepackage{url}            
\usepackage{booktabs}       
\usepackage{amsfonts}       
\usepackage{nicefrac}       
\usepackage{microtype}      
\usepackage{cleveref}       
\usepackage{lipsum}         
\usepackage{graphicx}
\usepackage{natbib}
\usepackage{doi}
\usepackage{multirow}
\usepackage{makecell}
\usepackage{comment}
\usepackage{svg}
\usepackage{xcolor}
\usepackage{tabularray}
\usepackage{newfloat}
\DeclareFloatingEnvironment[name={Supplementary Figure}]{suppfigure}
\usepackage{sidecap}
\sidecaptionvpos{figure}{c}

\usepackage{colortbl}
\usepackage{float}
\usepackage{adjustbox}
\usepackage{siunitx}
\usepackage{circuitikz}
\usepackage{tikz} 
\usetikzlibrary {arrows.meta,shapes,positioning,calc,math}
\usepackage{hyperref}
\hypersetup{
    colorlinks=true,
    linkcolor=blue,
    anchorcolor=blue,
    citecolor=blue,
    filecolor=black,   
    urlcolor=blue,
    pdftitle={Overleaf Example},
    pdfpagemode=FullScreen,
    }

\def\BibTeX{{\rm B\kern-.05em{\sc i\kern-.025em b}\kern-.08em
    T\kern-.1667em\lower.7ex\hbox{E}\kern-.125emX}}
\usepackage{balance}

\title{SOPEG: Short-Term Orbit Prediction and Ephemeris Generation for LEO Satellites}

\newif\ifuniqueAffiliation
\uniqueAffiliationtrue

\ifuniqueAffiliation 
\author{\hspace{1mm}Kannan Selvan\thanks{kannan.selvan@uwasa.fi} \\
	School of Technology and Innovations\\
	University of Vaasa\\
	Finland \\
    \And
	\hspace{1mm}Abol Basher \\
	School of Technology and Innovations\\
	University of Vaasa\\
	Finland \\
	\And
	\hspace{1mm}Elham Ahmadi \\
	School of Technology and Innovations\\
	University of Vaasa\\
	Finland \\
	\And
	\hspace{1mm}Fabricio S. Prol \\
	Finnish Geospatial Research Institute\\
	National Land Survey\\
	Finland \\
	\And
	\hspace{1mm}Petri Välisuo \\
	School of Technology and Innovations\\
	University of Vaasa\\
	Finland \\
	\And
	\hspace{1mm}Heidi Kuusniemi \\
	Faculty of Information Technology \\
    and Communication Sciences\\
	Tampere University\\
	Finland \\
}
\else
\usepackage{authblk}

\author[1]{%
	\href{https://orcid.org/0000-0000-0000-0000}{\usebox{\orcid}\hspace{1mm}David S.~Hippocampus\thanks{\texttt{hippo@cs.cranberry-lemon.edu}}}%
}
\author[1,2]{%
	\href{https://orcid.org/0000-0000-0000-0000}{\usebox{\orcid}\hspace{1mm}Elias D.~Striatum\thanks{\texttt{stariate@ee.mount-sheikh.edu}}}%
}
\affil[1]{Department of Computer Science, Cranberry-Lemon University, Pittsburgh, PA 15213}
\affil[2]{Department of Electrical Engineering, Mount-Sheikh University, Santa Narimana, Levand}
\fi

\renewcommand{\shorttitle}{\textit{SOPEG}}

\hypersetup{
pdftitle={A template for the arxiv style},
pdfsubject={q-bio.NC, q-bio.QM},
pdfauthor={David S.~Hippocampus, Elias D.~Striatum},
pdfkeywords={First keyword, Second keyword, More},
}

\begin{document}
\maketitle

\begin{abstract}
A machine-learning (ML) and deep-learning (DL) framework for high-precision satellite orbit prediction, \textit{SOPEG}, is proposed. \textit{SOPEG} aims at enabling autonomous onboard ephemeris generation in low Earth orbit (LEO) satellite systems. Multiple ML/DL models are trained using precise ephemeris data from the SWARM-A satellite to predict the satellite position and velocity. The models are designed to learn state offsets computed under predetermined time intervals. Comparative analysis demonstrates that a third-degree polynomial regression (PR) model under a non-recursive framework outperforms other models in terms of accuracy and robustness. Moreover,  \textit{SOPEG} maintains sub-millimeter level consistency with a reference precise ephemeris for approximately five hours under recursive forecasting. In this study, we also propose a compact 302-bit ephemeris message structure, which encodes the predicted states with millimeter-level precision into a transmission-ready format. The proposed approach minimizes the dependency on the ground segment updates, offering a scalable solution for orbit prediction in LEO satellite missions.	
\end{abstract}


\section{Introduction}
The exponential growth of space-based technology, satellite communication, and global internet infrastructure has led to an unprecedented surge in the deployment of new satellites, especially in low Earth orbit (LEO) \citep{ITU}. This proliferation includes well-established constellations such as Orbcomm, Iridium, and Globalstar as well as emerging mega constellations like SpaceX, Starlink, OneWeb, and Amazon Kuiper \citep{Kozhaya, Curzi, Saroufim, Huang, Stock, Prol, Kassas}. The continuous emergence of LEO constellations, comprising networks of small satellites, is transforming the landscape of space-based communication, Earth observation, and positioning, navigation, and timing (PNT) services \citep{Ruben, Ebadi, Menzione}. Dense orbital geometry, improved position dilution of precision (PDOP), stronger signal strength, and faster satellite velocity in LEO are expected to offer significant benefits compared to traditional global navigation satellite systems (GNSS), making them increasingly attractive for the next-generation of space-based services \citep{LeGNSS, KAAN, Khalife, Mostafa, Morales, More, Mortlock}. With LEO satellite constellations becoming increasingly prominent in space infrastructure, the need for precise orbit prediction is becoming a critical requirement for efficient operation, mission planning, and safety of these constellations \citep{Xu, Zkassas, Pelton, Curzi}. In particular, the orbit prediction model facilitates the ephemeris generation, a compact and reliable message format that encodes the satellite orbit, enabling navigation and positioning, trajectory planning, and operation with minimal dependency on the ground segment \citep{Ceresoli, Guo, Montenbruck}.

LEO satellites, being relatively close to the Earth's surface experiences Earth's gravitational forces, atmospheric drag, solar radiation pressure, magnetic forces, rapid orbital decay, and the influence of the Sun and moon \citep{Vetter, Zhuang, GuoY}. Therefore, various analytical and numerical methods have been developed considering these factors. Analytical propagators, such as the simplified general perturbation 4 (SGP4), are physics-based models commonly utilized in generating ephemeris by employing mean orbital elements and simplified dynamical models \citep{Vallado}. It is computationally efficient but lacks in terms of accuracy due to the challenges in deriving higher-order solutions.\citep{Tian}. On the other hand, numerical method involves integrating the equations of motion to predict the satellite orbit \citep{Montenbruck1992}. Numerical propagators incorporate precise force models that are omitted by SGP4 \citep{Palmer}. Though the physics-based numerical method yields orbit predictions accurate to within meters, it requires significant computational capabilities. With rapid growth in computational power, machine learning (ML) and deep-learning (DL) algorithms can be considered as promising alternatives for predicting satellite orbits. Although DL models, such as Long Short-Term Memory (LSTM) and Artificial Neural Network (ANN), achieved better accuracy compared to analytical methods \citep{Jadala, Gou}, they typically demand large, high-quality datasets and computational requirements. Furthermore, existing studies implemented a hybrid approach combining ML and physics-based methods \citep{Liu, Ahmad}. \cite{Liu}, for instance, demonstrated 20-30\% improvement in the orbit prediction accuracy. \cite{Ahmad}, also show improvements, leading to a 79\% reduction in position error. On another perspective, recent studies investigated LEO ephemeris error mitigation only using ML methods \citep{Mortlock, KozhayaK, kassasAdastra, El-kouba}. A detailed review of related literature, including the methods discussed in this study, is provided in \citep{Kselvan}. 

\begin{figure}[ht]
    \centering
    \includegraphics[width=0.75\linewidth]{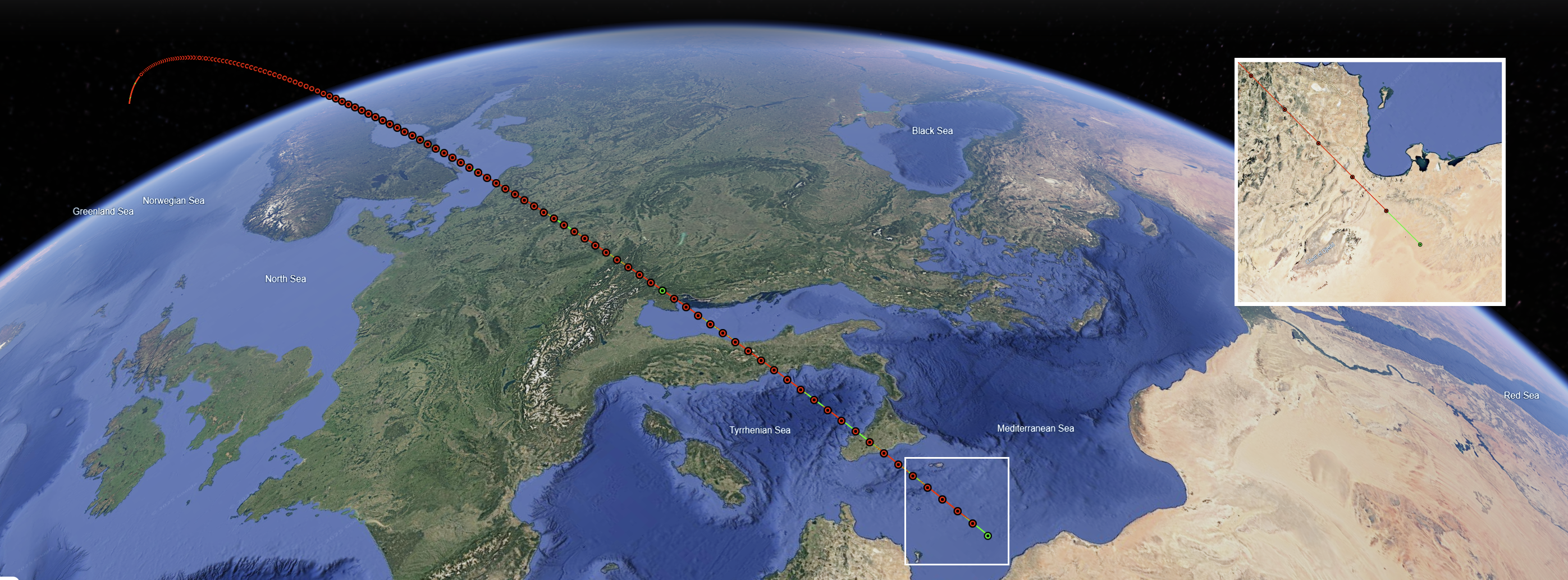}
    \caption{SWARM satellite non-recursive prediction trajectory using data from ESA’s SWARM Level 2 precise orbit products. The dataset corresponds to 30-minutes orbital pass on 04/10/2023 with an orbit inclination of approximately 87.35° and an altitude of about 462 km. Green line is the real orbit, green dots show the precise position provided every 10 seconds, red dots show the predicted positions 10 seconds ahead.}
    \label{fig:Figure_1}
\end{figure}

Aiming to alleviate the intricacies associated with the existing physics-based methods and hybrid approaches, prior work explored the potential of ML techniques to enhance the non-recursive (next-time step) orbit prediction accuracy \citep{Kselvan}. The ML techniques assessed include linear regression (LR), polynomial regression (PR), random Forests regression (RFR) and KNeighbors regression (kNN). However, the non-recursive prediction did not adequately meet the requirements of recursive (multi-step) propagation, which is critical for practical use. To overcome this limitation, this study aims to recursively propagate satellite orbit. In addition, the study extends the learning model by incorporating additional ML and DL methodologies. The methods include ML techniques such as decision tree regression (DT), extreme gradient boosting (XGBoost), partial Least Squares (PLS) regression, as well as DL techniques, which include a Transformer-based neural network (TDNN) model. An extensive analysis of all models is carried out based on non-recursive prediction to evaluate their ability to learn orbital dynamics. The best performing model is then subsequently extended for recursive (multi-step) prediction. The study aims to establish the practical feasibility of data-driven orbit prediction by addressing a fundamental operational limitation of current orbit determination frameworks. Precise ephemeris products provide highly accurate satellite states, generated through computationally intensive, physics-based processing pipelines, and typically available with a latency of approximately 21 days \citep{SWARML2}. Consequently, they are not directly usable for real-time operations or time-critical applications. Propagating orbits using physics-based models in LEO is theoretically possible, but achieving high accuracy requires precise knowledge of environmental parameters such as atmospheric density, solar flux, and satellite-specific properties (e.g., attitude and drag coefficients). These are either highly uncertain or computationally expensive to model in real-time and lead to rapid error growth \citep{Kunzi}. To address this operational limitation, the proposed approach leverages data-driven models trained on historical precise data to enable low-latency orbit prediction beyond the last available precise solution. This reduces reliance on continuous ground-based updates and eliminates the need for explicit onboard computations. Concurrently, an ephemeris design is developed, aiming to exemplify how the data-driven models could be used in a realistic scenario of LEO-PNT systems. The ephemeris is designed to prioritize compact data representation and efficient computation, thus making it well-suited for small satellites. The integration of ML/DL based predictions with effective ephemeris formatting is therefore aimed at supporting LEO-PNT systems. In this context, \textit{SOPEG} is proposed as a ML/DL framework enabling precise orbit prediction and generating compact ephemeris for LEO satellites.

Figure \ref{fig:Figure_1} is shown to exemplify the non-recursive prediction method adopted in this study. It serves to identify the best-performing model that is subsequently used in recursive prediction for improved orbit forecasting. The green line shows the real orbit of the SWARM satellite, derived by precise ephemeris. Precise satellite positions are available every ten seconds, indicated by green dots. This setup is intended to simulate a single orbit of a LEO satellite equipped with a GNSS receiver capable of performing precise orbit determination (POD), where positions are available at each time step. The ML/DL models predict the satellite's position ten seconds ahead (red dots), based on each preceding point or recent state (green dots). These predicted positions provide an accurate assessment of the model's performance. Following the selection of the best model, recursive predictions are applied to effectively generate broadcast ephemeris updates at ten-second intervals.

The key contributions of this work are summarized as follows:

\begin{itemize}
    \item A short-term offset-based orbit prediction and compact ephemeris generation framework, \textit{SOPEG}, is proposed for LEO-satellite using various ML and DL-based methods.  
    \item Different ML/DL architectures are compared for non-recursive orbit prediction.
    \item The influence of perturbed input dataset is assessed on the orbit prediction accuracy.
    \item Recursive prediction is applied to assess long-term prediction behavior and error propagation. 
    \item How the accuracy evolves over increasing time gaps from the training period is analyzed.   
    \item An ephemeris architecture is specifically designed using the best-performing model. 
    \item An open-sourced code is released to run the developed model \footnote{https://github.com/Kannan2107/SOPEG}. The preprocessed training and test data are also made available. 
\end{itemize}

This paper is organized as follows: Section \ref{Framework} presents the proposed orbit prediction framework and outlines general formulation along with descriptions of the ML/DL models considered. Section \ref{Experiment} describes the dataset used in this study, including information regarding input features, preprocessing, and evaluation metrics to assess the performance of different ML/DL models. Section \ref{Results} presents the results of non-recursive prediction in ideal conditions (no noise included), comparing the performance of ML/DL models and analyzing their accuracy using evaluation metrics. The section also focuses on the accuracy of the best-performing model in perturbed input conditions. Likewise, the recursive long-term prediction results for the best-performing model are reported. 
Section \ref{EphemerisDesign} outlines the approach used to design the ephemeris message, highlighting how orbit states can be structured into a compact, transmission-ready format. Section \ref{Conclusion} concludes the paper by summarizing the key findings, highlighting their implications for future LEO-PNT applications.

\begin{figure}[ht]
    \centering
    \begin{tabular}{c}
    \hspace{25 pt}\includegraphics[trim=0cm 0cm 0cm 0cm, clip=true, angle=0, scale = 0.65, width=\columnwidth]{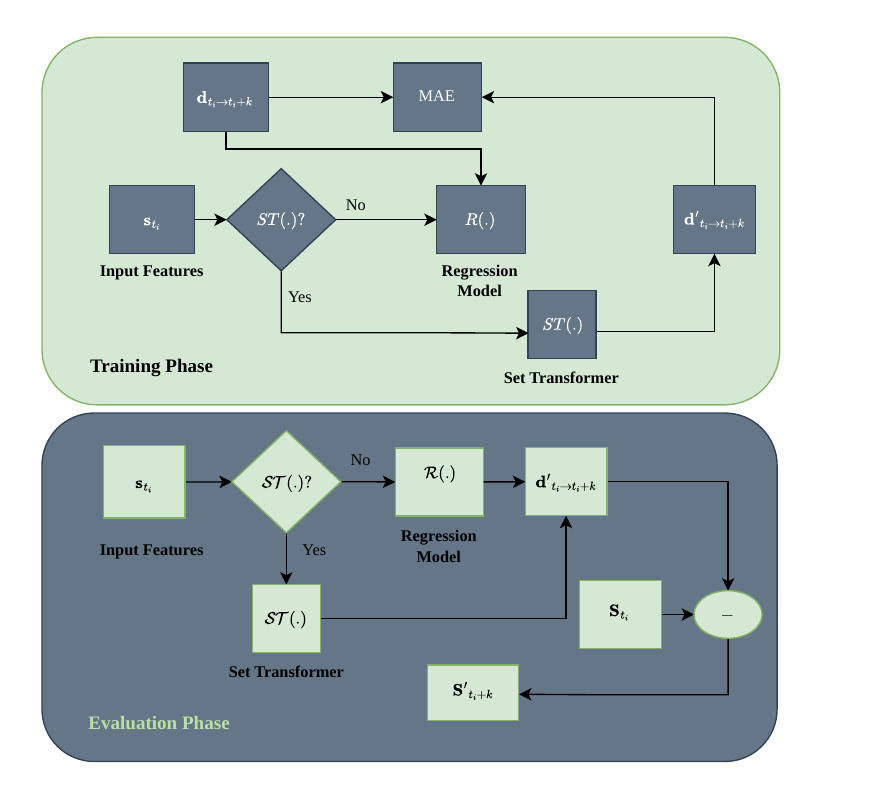}  \\
    \end{tabular}
    \caption{Proposed orbit prediction (non-recursive scenario) framework displaying the model training in the upper panel and the usage and evaluation in the lower panel. Here, $\mathbf{s}_{t_{i}}$ is the input features, $\mathcal{R}(.)$ is the regression model, and $\mathcal{ST}(.)$ stands for set transformer. On the other hand, $\mathbf{S}_{t_{i}}$ stands for state vector containing position and velocity at the timestamp $t_{i}$, $\mathbf{d'}_{t_{i}\rightarrow t_{i}+k}$ is the predicted offset vector, and $\mathbf{S'}_{t_{i}+k}$ is the predicted state vector containing the predicted position and velocity after $k$ seconds, i.e., at a timestamp $t_{i}+k$.}  
    \label{ProposedFramework_Training_Inference}
\end{figure}

\section{Proposed Framework} \label{Framework}

We define the LEO satellite position and velocity vectors at timestamp $t_i$ as: 
\begin{equation}
    \mathbf{p}_{t_{i}} = \begin{bmatrix}
    P^{X}_{t_{i}} & P^{Y}_{t_{i}} & P^{Z}_{t_{i}}
    \end{bmatrix}^\top,
    \quad
    \mathbf{v}_{t_{i}} = \begin{bmatrix}
    V^{X}_{t_{i}} & V^{Y}_{t_{i}} & V^{Z}_{t_{i}}
    \end{bmatrix}^\top,
\end{equation}
where $X, Y, Z$ represent 3-dimensional space, $\top$ denotes the transpose, and $i \in \{ 0,1,2, \dots, T \}$. The input feature vector $\mathbf{s}_{t_i}$ represents the corresponding state vector formulated as:
\begin{equation}
    \mathbf{s}_{t_i} = 
    \begin{bmatrix}
    \mathbf{p}_{t_i} \\
    \mathbf{v}_{t_i}
    \end{bmatrix}.
    \label{state_vector}
\end{equation}

Given a trained regression model $\mathcal{R}(.)$, the objective of this study is to predict the satellite position and velocity at a future timestamp $t_{i}+k$, non-recursively or recursively, using the state at $t_i$.

\textbf{Problem Statement (Non-recursive):} The objective of this part is to determine the $k$ (s) interval LEO-satellite position $\mathbf{p}_{t_{i}+k} = \begin{bmatrix} P^{X}_{t_{i}+k} & P^{Y}_{t_{i}+k} & P^{Z}_{t_{i}+k} \end{bmatrix}^\top$,
and velocity $\mathbf{v}_{t_{i}+k} = \begin{bmatrix} V^{X}_{t_{i}+k} & V^{Y}_{t_{i}+k} & V^{Z}_{t_{i}+k}\end{bmatrix}^\top$,
at the timestamp {$t_{i}+k$}, non-recursively, where $i \in \{ 0,1,2, \dots, T \}$.

\textbf{Problem Statement (Recursive):} The objective of this part is to determine the $k_{j}$ (s) interval LEO-satellite position $\mathbf{p}_{t_{i}+k_{j}} = \begin{bmatrix} P^{X}_{t_{i}+k_{j}} & P^{Y}_{t_{i}+k_{j}} & P^{Z}_{t_{i}+k_{j}} \end{bmatrix}^\top$, 
and velocity $\mathbf{v}_{t_{i}+k_{j}} = \begin{bmatrix} V^{X}_{t_{i}+k_{j}} & V^{Y}_{t_{i}+k_{j}} & V^{Z}_{t_{i}+k_{j}} \end{bmatrix}^\top$,
recursively, where $j \in \{1,2,3, \dots \}$, $k_j$ is increasing by $k$ (seconds) in each step. 

Given the LEO-satellite's position and velocity at timestamp $t_{i}$, denoted by $\mathbf{P}_{t_{i}}$ and $\mathbf{V}_{t_{i}}$, and the position and velocity at timestamp $t_{i} + k$, denoted by $\mathbf{P}_{t_{i}+k}$ and $\mathbf{V}_{t_{i}+k}$, respectively, the offsets (displacement vector) between these two positions and two velocities in two different timestamps is defined as follows:
\begin{align}
    \mathbf{d}_{{t_{i}\rightarrow t_{i}+k}} = \begin{bmatrix}
    \Delta \mathbf{p}_{t_i \to t_{i}+k} \\
    \Delta \mathbf{v}_{t_i \to t_{i}+k}
    \end{bmatrix},
    \label{offset_vector}
\end{align}
with
\begin{align}
   \Delta \mathbf{p}_{t_i \to t_{i}+k} = \mathbf{p}_{t_{i}} - \mathbf{p}_{t_{i}+k},
    \quad
   \Delta \mathbf{v}_{t_i \to t_{i}+k} = \mathbf{v}_{t_{i}} - \mathbf{v}_{t_{i}+k}.
\end{align}
These position and velocity offsets can be used as ground truth to train a regression model, and later the trained model can be used to predict the offsets. The predicted offsets are then used to compute the position and velocity in $k$ seconds apart.     
In this study, various types of regression models, $\mathcal{R}(.)$, are trained using the position and velocity features $\mathbf{s}_{t_{i}}$ at timestamp $t_{i}$ to learn the 3-dimensional offsets $\mathbf{d}_{{t_{i}\rightarrow t_{i}+k}}$.

In the inference phase, the position and velocity feature (test) data $\mathbf{s}_{t_{i}}$ defined in Eq. \eqref{state_vector} at timestamp $t_{i}$ can be fed to trained regression model $\mathcal{R}(.)$ to predict the position and velocity offsets $\mathbf{d'}_{{t_{i}\rightarrow t_{i}+k}} = \begin{bmatrix}
\Delta \mathbf{p'}_{t_i \to t_{i}+k}^\top
& \Delta \mathbf{v'}_{t_i \to t_{i}+k}^\top
\end{bmatrix}^\top$.
These offsets are used to calculate the position and velocity in a timestamp $t_{i}+k$ as:
\begin{equation}
    \mathbf{p'}_{t_{i}+k} = \mathbf{p}_{t_i} - \Delta \mathbf{p'}_{t_i \rightarrow t_{i}+k},
    \quad
    \mathbf{v'}_{t_{i}+k} = \mathbf{v}_{t_i} - \Delta \mathbf{v'}_{t_i \rightarrow t_{i}+k},
\end{equation}
where $\mathbf{p'}_{t_{i}+k}$ and $\mathbf{v'}_{t_{i}+k}$ are the predicted position and velocity at timestamp $t_{i}+k$. The model training and inference procedures are illustrated in Figure~\ref{ProposedFramework_Training_Inference}.   

The calculated additional orbital parameters, including acceleration, $\mathbf{a}_{t_{i}} = \begin{bmatrix} A^{X}_{t_i} & A^{Y}_{t_i} & A^{Z}_{t_i} \end{bmatrix}^\top$, semi-major axis, $Sm_{t_{i}}$, inclination, $I_{t_{i}}$, and eccentricity, $E_{t_{i}}$ are also used to train and test the regression model in this study. The orbital parameters can be expressed in the following way: $\mathbf{m}_{t_{i}} = \begin{bmatrix} \mathbf{a}_{t_{i}}^\top & I_{t_{i}} & Sm_{t_{i}} & E_{t_{i}} \end{bmatrix}^\top$. The orbital parameters can be added with the position and velocity feature data and the augmented state vector becomes $\mathbf{s}_{t_i} = \begin{bmatrix}
    \mathbf{p}_{t_i}^\top &
    \mathbf{v}_{t_i}^\top &
    \mathbf{m}_{t_{i}}^\top
\end{bmatrix}^\top$. These updated features are used to train and test the regression model for non-recursive prediction.  

Additionally, to capture real-world scenarios and adapt to the increased variability and uncertainty in the data, additive white Gaussian noise, $n \sim \mathcal{N}(\mu, \sigma^{2})$, is added to the data with $\mu$ is the mean and $\sigma^{2}$ is the variance as:

\begin{equation}
    \tilde{\mathbf{p}}_{t_i} = \mathbf{p}_{t_i} + \mathbf{n}^{p}_{t_i},
    \quad
    \tilde{\mathbf{v}}_{t_i} = \mathbf{v}_{t_i} + \mathbf{n}^{v}_{t_i},
    \quad
    i \in \{ 0,1,2, \dots, T \},
\end{equation}
where additive, zero-mean white Gaussian noise terms in the position ($\mathbf{n}^{p}_{t_i}$) and velocity ($\mathbf{n}^{v}_{t_i}$) measurements at time $t_i$ are denoted as:
\begin{equation}
    \mathbf{n}^{p}_{t_i} \sim \mathcal{N}\!\left( \mathbf{0}, \sigma_p^{2} \mathbf{I} \right),
    \quad
    \mathbf{n}^{v}_{t_i} \sim \mathcal{N}\!\left( \mathbf{0}, \sigma_v^{2} \mathbf{I} \right),
\end{equation}
where $\mathbf{I}$ denotes the identity matrix. Accordingly, the noisy state vector is defined as:
\begin{equation}
    \tilde{\mathbf{s}}_{t_i}= 
    \begin{bmatrix}
        \tilde{\mathbf{p}}_{t_i} \\
        \tilde{\mathbf{v}}_{t_i}
    \end{bmatrix}.
\end{equation}

The noise is generated considering $\mu$ = 0, and standard deviation $\sigma_{p}$ = \{10, 20, 30, 40\} cm for position and $\sigma_{v}$ = \{0.01, 0.02, 0.03, 0.04\} cm/s for velocity. These values represent conservative upper bounds on residual state uncertainty after POD using high-grade spaceborne GNSS receivers. The reason for selecting these levels are detailed in section \ref{Dataprep}. 

These noises are added to the LEO-satellite's precise trajectories, and the offsets vector under noisy conditions is computed as:

\begin{equation}
    \Delta \mathbf{p}_{t_i \rightarrow t_{i}+k} =
    \tilde{\mathbf{p}}_{t_i} - \mathbf{p}_{t_{i}+k},
    \quad
    \Delta \mathbf{v}_{t_i \rightarrow t_{i}+k} =
    \tilde{\mathbf{v}}_{t_i} - \mathbf{v}_{t_{i}+k}.
\end{equation}

Here, the objective of the regression model $\mathcal{R}(.)$ is to learn from noisy position and velocity feature data to predict the corresponding offsets. The trained model then infers these offsets from noisy inputs, and the future state is recovered as:

\begin{equation}
    \mathbf{p'}_{t_{i}+k} =
    \tilde{\mathbf{p}}_{t_i} - \Delta \mathbf{p'}_{t_i \rightarrow t_{i}+k},
    \quad
    \mathbf{v'}_{t_{i}+k} =
    \tilde{\mathbf{v}}_{t_i} - \Delta \mathbf{v'}_{t_i \rightarrow t_{i}+k}.
\end{equation}

The predicted offsets will be used to compute the precise position and velocity at the timestamp $t_{i}+k$ under noisy conditions.   
The computed position and velocity are compared to the precise position and velocity to evaluate the model prediction accuracy under perturbed input conditions. The evaluation not only highlights the model prediction accuracy but also reveals robustness to residual uncertainty and the ability to infer meaningful trends from perturbed input data.

For recursive prediction, given a set of position and velocity values $\mathbf{p}_{t_i}$ and $\mathbf{v}_{t_i}$ at the timestamp $t_{i}$, respectively, the regression model, $\mathcal{R}(.)$ will predict offset, $\mathbf{d'}_{t_{T}\rightarrow t_{T}+k_{j}}$ (it can also be written as, $\mathbf{d'}_{t_{T}\rightarrow k_{1}}$), where \{i = T\} and \{j= 1\}. This offset $\mathbf{d'}_{t_{T}\rightarrow t_{T}+k_{1}}$ can be used to determine the $\{i=T+k_{1}\}$ $^{th}$ or \{$k_{1}$\}$^{th}$ position and velocity as:

\begin{equation}
    \mathbf{d'}_{t_T \rightarrow t_T + k_1} =
    \begin{bmatrix}
        \Delta \mathbf{p'}_{t_T \rightarrow t_T + k_1}
        \\
        \Delta \mathbf{v'}_{t_T \rightarrow t_T + k_1}
    \end{bmatrix},
\end{equation}

Using the predicted offsets, the position and velocity at $t_T + k_1$ are computed as:
\begin{equation}
    \mathbf{p'}_{t_T + k_1} =
    \mathbf{p}_{t_T} - \Delta \mathbf{p'}_{t_T\rightarrow t_T + k_1},
    \quad
    \mathbf{v'}_{t_T + k_1} = \mathbf{v}_{t_T} - \Delta \mathbf{v'}_{t_T \rightarrow t_T + k_1},
\end{equation}
Then, the predicted state vector is:
\begin{equation}
    \mathbf{S'}_{t_T + k_1} =
    \begin{bmatrix}
        \mathbf{p'}_{t_T + k_1} \\
        \mathbf{v'}_{t_T + k_1}
    \end{bmatrix}.
\end{equation}

In the next iteration, this predicted position $\mathbf{p'}_{t_T + k_1}$, and velocity $\mathbf{v'}_{t_T + k_1}$ will be added in the position and velocity feature data, $\mathbf{s}_{t_{i}+k_{1}} = \begin{bmatrix} \mathbf{s}_{t_{i}} & \mathbf{p'}_{t_T + k_1} & \mathbf{v'}_{t_T + k_1}\end{bmatrix}^\top$ ($\mathbf{s}_{t_{0}}$ will be removed from $\mathbf{s}_{t_{i}}$, therefore, $i = 1, 2, \dots, T$)  and fed to regression model $\mathcal{R}(.)$ to predict offsets $\mathbf{d'}_{t_{T}\rightarrow t_{T}+k_{j}}$ (it also can be written as $\mathbf{d'}_{k_{1}\rightarrow k_{2}}$), where \{i = T\} and \{j= 2\}, which can be used to calculate \{$i=T+k_{2}$\}$^{th}$ or \{$k_{2}$\}$^{th}$ position $\mathbf{p'}_{t_{T}+k_{2}}$, and velocity $\mathbf{v'}_{t_{T}+k_{2}}$.
Similarly, in the successive iterations, the regression model $\mathcal{R}(.)$ will predict offsets, \{\dots, $\mathbf{d'}_{t_{T}\rightarrow t_{T}+k_{3}}$, $\mathbf{d'}_{t_{T}\rightarrow t_{T}+k_{4}}$, $\mathbf{d'}_{t_{T}\rightarrow t_{T}+k_{5}}$, $\mathbf{d'}_{t_{T}\rightarrow t_{T}+k_{6}}$, \dots \}, which can be used to calculate the predicted positions \{$\dots, \mathbf{p'}_{t_{T}+k_{3}}, \mathbf{p'}_{t_{T}+k_{4}}, \mathbf{p'}_{t_{T}+k_{5}}, \mathbf{p'}_{t_{T}+k_{6}}, \dots \}$, and predicted velocities \{$\dots, \mathbf{v'}_{t_{T}+k_{3}}, \mathbf{v'}_{t_{T}+k_{4}}, \mathbf{v'}_{t_{T}+k_{5}}, \mathbf{v'}_{t_{T}+k_{6}}, \dots \}$. Each time a new predicted position and velocity feature vector is added to the feature data, $\mathbf{s}_{t_{i}}$, one of the oldest position and velocity feature vectors from $\mathbf{s}_{t_{i}}$ will be removed. This operation will save memory.

\begin{figure}[ht]
    \centering
    \includegraphics[width=\linewidth]{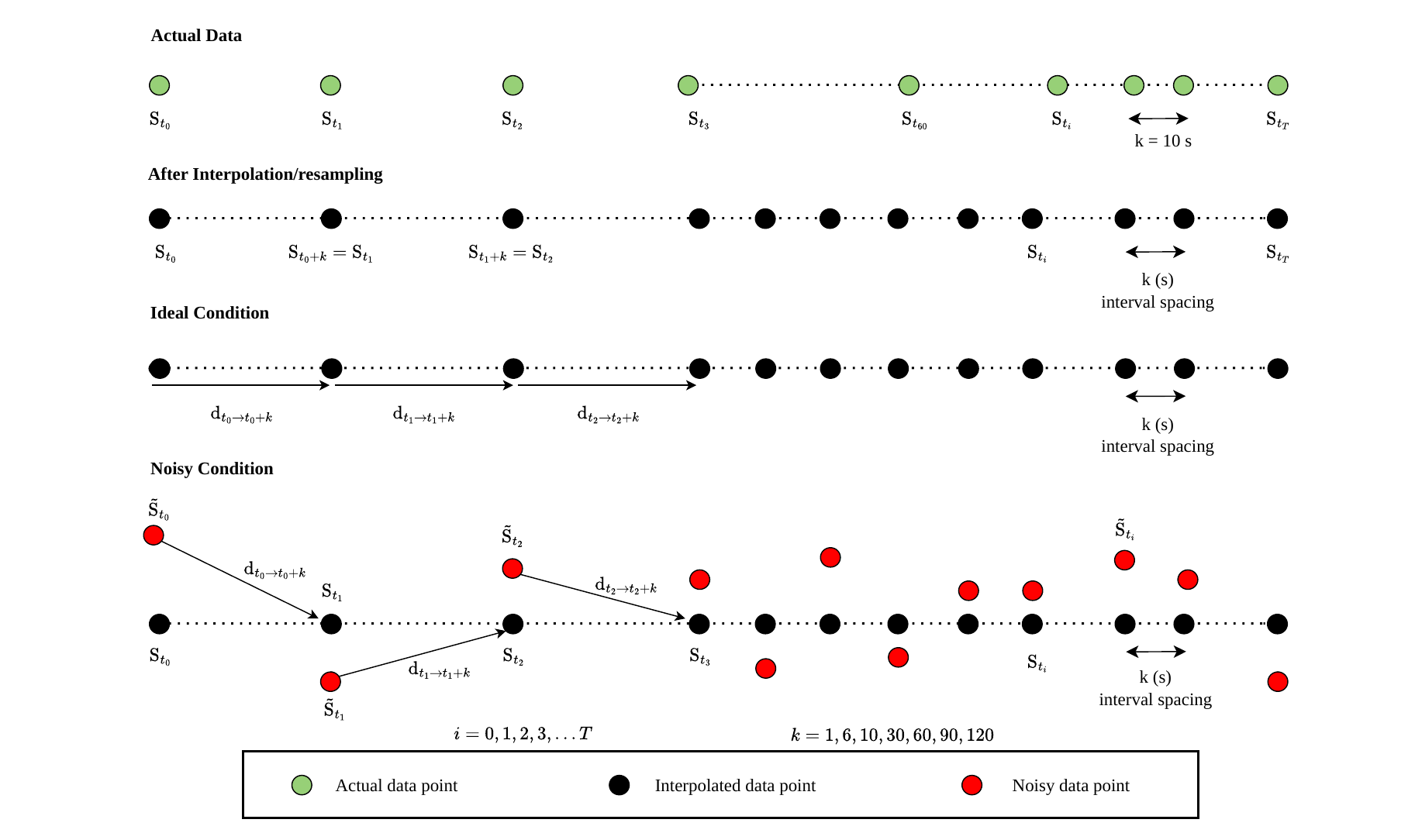}
    \caption{Offset learning in idealized conditions and perturbed input conditions upon preprocessing the actual data through spline interpolation and standardization. The ephemeris data with a 10-second sampling interval is illustrated, followed by spline Interpolation at k-second intervals. In the ideal case, the model learns the offset between the true current and next positions using clean data points, while in the perturbed condition, the offset is learned from the current perturbed state to the actual clean data point.}
    \label{fig:Figure_3}
\end{figure}

Figure \ref{fig:Figure_3} provides a conceptual illustration of the data included in the models in both scenarios: (a) offset learning by utilizing ideal state vectors, and (b) offset learning with perturbed input vectors. This visualization highlights how the model adjusts under uncertainty while ensuring consistency. The prediction model is designed to estimate short-term satellite state changes with high temporal resolution and robustness, even in the presence of residual state uncertainties. These estimated positions and velocities serve as the foundation for generating future states of the satellite. The developed method adopts non-recursive prediction, where each future state is directly derived from the current known state. The recursive prediction is then applied to the best-performing model. In \textbf{algorithm I}, we have shown the training and evaluation procedures of our proposed approach.

\begin{table}
    \centering
    \begin{tabular}{c|l}
      \hline
       \multicolumn{2}{c}{\textbf{Algorithm I:}  k interval (s) position and velocity determination of LEO-satellite} \\ \cline{1-2}
        1 & \textbf{Inputs:} Position $\mathbf{p}_{t_i}$, Velocity $\mathbf{v}_{t_i}$, orbital parameters $\mathbf{m}_{t_{i}}$, Interval k; $i = 0, 1, 2, \dots T$; \\ 
        & We assume that each successive position and velocity will be at a $k$ seconds apart.\\
        2 & \textbf{Outputs:} Position and velocity offset vector $\mathbf{d}_{t_i} = \begin{bmatrix}
            \Delta \mathbf{p}_{t_i}^\top
            & \Delta \mathbf{v}_{t_i}^\top
        \end{bmatrix}^\top$  \\
        3& Where, \\ 
        4& $\mathbf{p}_{t_{i}} = \begin{bmatrix}
        P^{X}_{t_{i}} & P^{Y}_{t_{i}} & P^{Z}_{t_{i}}
        \end{bmatrix}^\top$, \,\,
        $\mathbf{v}_{t_{i}} = \begin{bmatrix}
        V^{X}_{t_{i}} & V^{Y}_{t_{i}} & V^{Z}_{t_{i}}
        \end{bmatrix}^\top$, \, $i \in \{ 0,1,2, \dots, T \}$\\
        5& Features: $\mathbf{s}_{t_i} = \begin{bmatrix}
            \mathbf{p}_{t_i}^\top &
            \mathbf{v}_{t_i}^\top 
        \end{bmatrix}^\top$\\
        & \textbf{if} orbital parameters are used:\\
        & \quad $\mathbf{m}_{t_i}=\begin{bmatrix}
        \mathbf{a}_{t_i}^{\top} & I_{t_i} & Sm_{t_i} & E_{t_i}
        \end{bmatrix}^{\top}$\\
        & \quad $\mathbf{s}_{t_i}= \begin{bmatrix}
        \mathbf{s}_{t_i}^{\top} &  \mathbf{m}_{t_i}^{\top}
        \end{bmatrix}^{\top}$\\
        & \textbf{else}\\
        & \quad $\mathbf{s}_{t_i} = \mathbf{s}_{t_i}$\\
        6&Ground Truth offsets: $\mathbf{d}_{{t_{i}\rightarrow t_{i}+k}} = \begin{bmatrix}
            \Delta \mathbf{p}_{t_i \to t_{i}+k}^\top
            & \Delta \mathbf{v}_{t_i \to t_{i}+k}^\top
        \end{bmatrix}^\top$,\\ 
        7& $\Delta \mathbf{p}_{t_i \to t_{i}+k} = \mathbf{p}_{t_{i}} - \mathbf{p}_{t_{i}+k},
        \,\,\,
        \Delta \mathbf{v}_{t_i \to t_{i}+k} = \mathbf{v}_{t_{i}} - \mathbf{v}_{t_{i}+k}$\\
        8& Position-velocity pair: $\begin{bmatrix}
        \mathbf{p}_{t_i}^\top &
        \mathbf{v}_{t_i}^\top
        \end{bmatrix}^\top$; \hspace{12 pt} $i^{th}$ second position and velocity\\
        &\\
        9&\textbf{Training:}\\
        10& Trained Regression Models $\leftarrow$  $\mathbf{s}_{t_{i}}$, $\mathbf{d}_{t_{i}+k}$ to the regression model, $\mathcal{R}(.)$ \\
        11& \textbf{if} $\mathcal{R}(.)$ is $\mathcal{ST}(.)$: \\
        & \hspace{12 pt} \textbf{for} number of training epochs \textbf{do}:\\
        & \hspace{24 pt} $\mathbf{d'}_{t_{i}\rightarrow t_{i}+k}$ $\leftarrow$  $\mathbf{s}_{t_{i}}$ to the regression model, $\mathcal{ST}(.)$; \hspace{8 pt} $\mathcal{ST}(.)$: Set Transformer, $\mathbf{d'}_{t_{i}\rightarrow t_{i}+k}$: Predicted offsets \\
        & \hspace{24 pt}Compute $L_{ST}$: $L_{ST}$ = $MAE(\mathbf{d}_{t_{i}\rightarrow t_{i}+k}, \mathbf{d'}_{t_{i}\rightarrow t_{i}+k})$;\hspace{12 pt} $MAE$: Mean absolute error\\
        & \hspace{24 pt}Compute $\theta_{ST} \leftarrow \theta_{ST} + \alpha \nabla_{\theta_{ST}}$;\hspace{12 pt} $\theta_{ST}$: Weights, $\alpha$: Learning rate, $\nabla$:  Gradients \\
        & \hspace{24 pt} Update $\mathcal{ST}(.)$\\
        & \hspace{12 pt} \textbf{end for}\\
        &\textbf{end if}\\
        & \\
        12& \textbf{Evaluation:}\\ 
        13& Given a trained regression model $\mathcal{R}(.)$, position and velocity feature data $\mathbf{s}_{t_{i}}$ \\
        & Determine k interval position and velocity of a LEO-satellite:\\
        14& $\mathbf{d'}_{t_{i}\rightarrow t_{i}+k}$ = $\mathcal{R}(\mathbf{s}_{t_{i}})$\\
        15& $\mathbf{p'}_{t_i+k} = \mathbf{p}_{t_i} - \Delta \mathbf{p'}_{t_i \rightarrow t_i+k},
        \,\,
        \mathbf{v'}_{t_i+k} = \mathbf{v}_{t_i} - \Delta \mathbf{v'}_{t_i \rightarrow t_i+k}$\\
        & $\mathbf{S'}_{t_i+k} =\begin{bmatrix}
        \mathbf{p'}_{t_i+k}^{\top} &
        \mathbf{v'}_{t_i+k}^{\top}
         \end{bmatrix}^{\top}$\\
        &\\
        16& \textbf{Results:} k interval position and velocity of a LEO-satellite,\\
        & Non-recursive: predicted state $\mathbf{S'}_{t_i + k}$\\
        & Recursive: predicted state sequence $\{ \mathbf{S'}_{t_T + k_j} \}$ for $j \geq 1$\\
        \hline

    \end{tabular}
    \label{tab:placeholder}
\end{table}

\subsection{Selected Regression Models} \label{Methods}

In this study, different ML/DL models were utilized to predict the SWARM-A satellite orbital position and velocity precisely. The models include (a) Linear regression (LR), (b) Polynomial regression (PR), (c) Decision tree regression (DT), (d) Random forest regression (RFR), (e) Extreme Gradient Boosting (XGBoost) regression, (f) Partial Least Squares (PLS) regression, and (g) Set Transformer~\citep{Lee}. The following subsections provide a detailed description of each model, including its general mathematical formulation and its relevance to orbit prediction. The developed structure enables a systematic comparison of the models, providing insights into their strengths, limitations, and suitability for orbit predictions.

\subsubsection{Linear Regression}
Linear regression (LR) model is one of the most widely used modeling techniques due to its simplicity, interpretability, and computational efficiency \citep{James2023, Arnas}. In general, it describes the relationship between a dependent variable, $y$, and one or more independent variables, $x$. The LR model can be expressed as:  

\vspace{-1em} 
\begin{center}
\begin{equation}
    y = \beta_0 + \beta_1 x_1 + \beta_2 x_2 + ... + \beta_n x_n + \epsilon \label{eqn: equation1}
\end{equation}
\end{center}

Here, $x_1, x_2,...x_n$ represent the input data, and  $y$ stands for the predicted outputs. The parameters $\beta_1, \beta_2, ... \beta_n$ are the learned coefficients that determine how each feature contributes to the predicted outputs. The variable $\beta_0$ represents the $y$-intercept and $\epsilon$ denotes the residual error. 

Optimal coefficients, $\beta$, are obtained by constructing a design matrix, $\mathbf{X}^{(n,p)}$, where each row contains $p$ independent variables of $n$ samples and multiplying its pseudo inverse with a column vector $\mathbf{Y}$ containing all dependent values $y_i$. 
\vspace{-1em} 
\begin{center}
\begin{equation}
\beta=(\mathbf{X}^T\mathbf{X})^{-1}\mathbf{X}\:\mathbf{Y} \label{eqn:OLS}
\end{equation}
\end{center}

\subsubsection{Polynomial Regression}
Polynomial regression (PR) is a regression algorithm that models the relationship between a dependent variable, $y$, and one or more independent variables, $X$, as an $n^{\text{th}}$ degree polynomial \citep{Oster}. The PR model is implemented as the data is non-linear in nature. The general formula for the PR model is given by:  

\begin{center}
\begin{equation}
    y = \beta_0 + \beta_1 x + \beta_2 x^2 + \beta_3 x^3 + \cdots + \beta_n x^n + \epsilon \label{eqn: equation2}
\end{equation}
\end{center}

Here, $y$ stands for the predicted outputs and $x^{i}, (i= 1, 2, 3...) $ are the input data. $\beta_1, \beta_2, ... \beta_n $ represents the coefficients of the polynomial term, and $\epsilon$ is the error term. $\beta_0$ stands for the y-intercept.

\subsubsection{Decision Trees Regression}
Decision Trees (DT) are a non-parametric supervised learning method that recursively splits the data into two categories at N levels of hierarchy. They are often trained using the Classification and Regression Tree (CART) algorithm \citep{breiman1984classification} and widely used due to their interpretability and effectiveness. The model predicts continuous values by breaking down the dataset into smaller subsets according to feature conditions \citep{Ville}. The final prediction is derived from the leaf node, typically expressed as the average of the target values contained within that node. The general formula for the DT model is given by:  

\begin{center}
\begin{equation}
    \hat{y}_m = f(x_m) = \frac{1}{n_m}\sum_{y \in Q_m} y    \label{eqn: equation4}
\end{equation}
\end{center}

where $\hat y_m$ is the predicted output and the function $f()$ represents the output of the leaf node reached for the given input vector $x_m$ and $Q_m$ is the data in the leaf node.

\subsubsection{Random Forests Regression}
Random Forest Regression (RFR) consists of a combination of simple decision tree regressors, each trained with a stochastically selected subset of the training data. RFR is a commonly used model due to its ability to handle large, diverse datasets. An ensemble learning technique that integrates the predictions from multiple decision trees to generate a more stable and reliable regressor and an accurate prediction. Based on the prediction of the individual tree, the model captures the non-linear relationships in the dataset \citep{Breiman}. The general formula for the RFR model is given by:  

\vspace{-1em} 
\begin{center}
\begin{equation}
    \hat{y} = \frac{1}{T} \sum_{t=1}^{T} f_t(x) \label{eqn: equation5}
\end{equation}
\end{center}

where $\hat y$ are the predicted outputs and $x$ are input data. $T$ represents the number of decision trees considered in the regression, and function $f_t()$ stands for the $t^{\text{th}}$ decision tree.

\subsubsection{Extreme Gradient Boosting Regression}
Extreme Gradient Boosting Regression (XGBoost) is an ensemble learning method that builds a predictive model by combining the predictions from multiple decision trees through an iterative process \citep{Chen}. The algorithm operates by progressively incorporating weak learners into the ensemble, with new trees trained on the residuals from previous stages to minimize the combined prediction loss, $\hat{y}-f_t(x)$. The training can be carried out by minimizing the prediction error using gradient descent optimization at each stage. The final prediction is obtained by combining the outputs of all trees. The general formula for the XGBoost model is given by:
    
\begin{center}
\begin{equation}
    \hat{y} = \sum_{t=1}^{T} f_t(x)   \label{eqn: equation6}
\end{equation}
\end{center}

where $\hat y$ are the predicted results and $x$ are the input data. $T$ represents the total number of boosting trees considered in the regression, and function $f_t()$ represents the $t^{\text{th}}$ decision tree.

\subsubsection{Partial Least Squares Regression}
Partial Least Squares (PLS) regression model is a linear method used for predicting dependent variables when independent variables are highly correlated \citep{lindgrenKernelAlgorithmPLS1993, Abdi}. The model projects the dependent and independent variables onto a new hyperplane that maximizes their mutual variance. Typically, the dimensionality of the independent variables is reduced as well. The regression is then performed in the new reduced hyperplane. The general formula of the PLS prediction model is given by:

\begin{center}
\begin{equation}
    \hat{y} = xwq   \label{eqn: equation7}
\end{equation}
\end{center}

where $x$ are the input data and $\hat y$ are the predicted outputs. The vector $w$ represents the weights used to construct the components, and $q$ is the coefficient linking these components to the predicted outputs.

\subsubsection{Set Transformer}
\begin{figure}[ht]
    \centering
    \includegraphics[trim=0cm 0cm 0cm 0cm, clip=true, angle=0, scale = 0.50, width=\columnwidth]{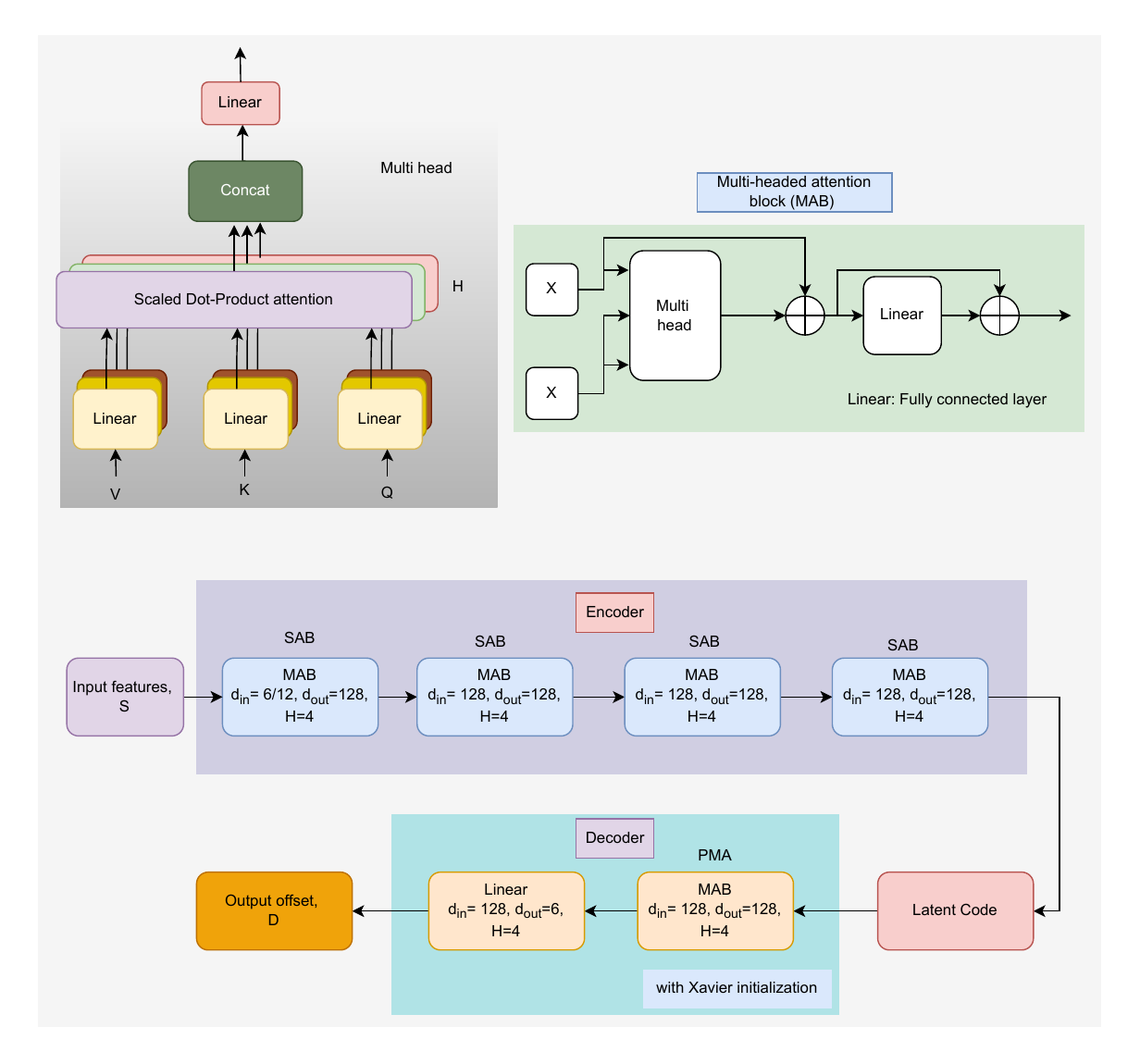}
    \caption{Modified set transformer architecture that has been used to learn the LEO-satellite ephemeris data to predict the offsets. Here, S and X represent the input features (i.e., $\mathbf{s}_{t_{i}}$). On the other hand, D represents the predicted offsets, $\mathbf{d'}_{t_{i}\rightarrow t_{i}+k}$. The $d_{in}$, $d_{out}$, and H stand for input features channel dimension, output features channel dimension, and head size, respectively.} 
    \label{fig: MSet-Transformer}
\end{figure}

A transformer-based deep neural network (TDNN) has also been used to predict position and velocity offsets to compute the next position and velocity of a SWARM-A Satellite. One variant of the Transformer is the Set Transformer~\citep{Lee}, $\mathcal{ST}(.)$, which has been considered in this study. The modified set transformer architecture is shown in Figure \ref{fig: MSet-Transformer}. TDNN consists of attention layers to learn relationships among input features by assigning distinct importance weights to each component of input data. In contrast to traditional sequence models, TDNN handles all inputs simultaneously, thereby increasing the efficiency and effectiveness in capturing complex dependencies~\citep{Lee}.

\textbf{Scale dot-product attention} is the sole reason behind the self-attention. The scaled dot-product attention takes as input a set of keys $K \in \mathbb{R}^{T \times d_{k}}$, queries $Q\in \mathbb{R}^{T \times d_{k}}$, and values, $V \in \mathbb{R}^{T \times d_{v}}$, where $d_{k}$, $d_{v}$, and {T} are the hidden dimensionalities of keys/queries, values and the sequence length, respectively.

\begin{center}
\begin{align}
    \text{Attention}(Q, K, V) = \text{softmax}\left(\frac{QK^\top}{\sqrt{d_k}} \right) V   \label{eqn: equation9}
\end{align}
\end{center}

The $Q$, $K$, and $V$ are the learned linear transformations of the input features, $\mathbf{s}_{t_{i}}$. Softmax converts similarity scores into attention weights, ensuring they sum to 1. The fraction is the similarity score between queries and keys, scaled by the dimension $d_k$ for stability. 

\textbf{Multi-headed attention} is introduced in~\citep{vaswani2017attention}. Instead of applying a single self-attention function, multi-headed attention first projects input $Q$, $K$, and $V$ onto \textbf{h}-dimensional sub-queries, sub-keys, and sub-values. These \textbf{h}-dimensional sub-queries, sub-keys, and sub-values are passed through the scaled dot-product attention and concatenated to form the final weight matrix. The multi-headed attention can be expressed in the following ways: 

\begin{equation}
    MH(Q, K, V) = Concat(H_{1}, H_{2}, H_{3} ...H_{h})W^{o}
\end{equation}
Where, 
\begin{equation}
    H_{i} = attention(QW_{i}^{Q}, KW_{i}^{Q}, VW_{i}^{Q}) \nonumber
\end{equation}

Here, $W_{i}^{Q} \in \mathbb{R}^{d_{model}\times d_{k}}$, $W_{i}^{K} \in \mathbb{R}^{d_{model}\times d_{k}}$, and $W_{i}^{V} \in \mathbb{R}^{d_{model}\times d_{v}}$ are the projection parameter matrices. In this study for the set transformer, we employ $h = 4$ heads.

The \textbf{Set Transformer}~\citep{Lee} consists of an encoder and a decoder. The authors have removed the position encoding and the dropout part of the multi-headed attention layer used in~\citep{vaswani2017attention}, and the modified multi-headed attention layer is used to design the set transformer. The set transformer has three different types of blocks: (a) Set attention block (SAB), (b) Induced set attention block (ISAB), and (c) Pooling by multihead attention (PMA). These three blocks are designed with a multi-headed attention block (MAB). In our modified set transformer, we removed the Layer Normalization~\citep{ba2016layer} from the MAB block of the encoder and added a linear layer after the PMA block in the Decoder. Moreover, we did not use the ISAB block in the modified set transformer. The complete architecture is shown in Figure \ref{fig: MSet-Transformer}. In this modified set transformer, we used four SAB blocks in the encoder and one PMA block in the decoder, followed by a linear layer. More information regarding how the SAB and PMA block function can be found in~\citep{Lee}. However, the position and velocity feature data, $\mathbf{s}_{t_{i}}$ 
is fed to the set transformer encoder, $E(.)$:

\begin{align}
    z := E(\mathbf{s}_{t_{i}})
\end{align}

Where $z$ is the encoded latent code, which is later fed to the Decoder, $D(.)$ to predict the offsets, $\mathbf{d'}_{t_{i}\rightarrow t_{i}+k}$: 

\begin{equation}
   \mathbf{d'}_{t_{i}\rightarrow t_{i}+k} = D(z)
\end{equation}

The predicted offsets are used to compute the position and velocity at a timestamp, $ t_{i}+k$.

The Set-Transformer has been trained using the Adam optimizer with a learning rate of 0.0001. The L1 loss function is used as a cost function to train the set-transformer. The L1 loss is less sensitive to outliers. The training is conducted on an Ubuntu Linux machine (20.04.6 LTS) with dual NVIDIA RTX 3090 GPUs. For 1-second interval data, the training batch size is set to 10000; for other intervals, it is set to 256. These hyperparameter settings are used to train the Set-Transformer with data in the GCRS and ITRF formats. The rest of the regression models have been trained and tested on a Dell Precision 3591 Intel(R) Core(TM) Ultra 9185H (2.30 GHz) running in Windows 11 Enterprise operating system.

\section{Experiments and Results} \label{Experiment}
\subsection{Dataset}
In this study, SWARM-A satellite precise ephemeris data in the SP3 format are used. SWARM-A is one of the three satellites in the ESA’s SWARM constellation, operating in a circular near-polar orbit at an altitude of 460 km \citep{Friis}. The ephemeris data includes time of observation, position, velocity, and satellite clock parameters sampled with a 10-second interval. This has been resampled to \(1, 6, 10, 30, 60, 90, 120\)-second intervals, based on a window-moving spline interpolation. The data is with respect to the International Terrestrial Reference Frame (ITRF) (Earth-fixed frame). A time series of satellite 3-D coordinates and velocities, the center of mass of the SWARM-A satellite, is used as the input features to train and validate the proposed approach for Ephemeris prediction. A total of 123 days of data is used for training and testing from 01/10/2023 to 01/02/2024. In addition, 24-hour data observed on 28/12/2023 from SWARM-B satellite is used only for testing the temporal generalization performance on the trained model. The dataset consists of daily orbit solutions derived from reduced-dynamic, physics-based orbit determination process. These products represent high-quality reference trajectories with an inherent 3-D position uncertainty on the order of a few centimeters \citep{SWARML2}.

\subsection{Data Preparation} \label{Dataprep}
The dataset undergoes a data processing pipeline which includes: 1) reading the position and velocity data; 2) conversion of the data from ITRF to Geocentric Celestial Reference System (GCRS), and 3) Cubic Spline interpolation. 
The data is converted from ITRF to GCRS frame, and the conversion is evaluated to determine whether it leads to improved prediction performance. Otherwise, the data remains in the ITRF representation without conversion for validation in ITRF format. In the next step, the interpolation is applied to the data. It is worth mentioning that we chose spline interpolation over Lagrange interpolation because Lagrange interpolation might have oscillatory behavior (also known as Runge's phenomenon) in the interpolating polynomial at higher orders. The resampled position and velocity data (interpolated position and velocity data) are then used to calculate additional orbital parameters, including acceleration, semi-major axis, inclination, and eccentricity. They serve as the additional input parameters used in training the models.

The input data to the ML/DL models is scaled using standard scaling as shown in Equation \ref{eqn: equation10}:

\begin{equation}
     D^{'} = (D - \mu)/\sigma
     \label{eqn: equation10}
\end{equation}

where $D$ is the actual data, $\mu$ is the mean value of $D$, and $\sigma$ is the range or standard deviation of $D$. After scaling, the dataset is divided into training and test subsets using a 70\%-30\% split.

The initial analysis involves training the model using precise ephemeris data, i.e., in ideal conditions. Further study is carried out to evaluate the model under perturbed condition. To simulate a similar condition, an additive white Gaussian noise is added to the positions and velocities of the ideal dataset. In this case, the position data is subjected to a standard deviation of 10–40 centimeters, while velocity measurements are described using a 0.01-0.04 cm/s standard deviation. These values represent residual state uncertainties produced by a high-grade spaceborne GNSS receiver after POD using Kalman filtering. In particular, the upper bounds of 40 cm and 0.04 cm/s correspond to residual uncertainties reported for SWARM and HY-2A missions. This accuracy level aligns with the performance metrics reported in \cite{Review}, representing the state-of-the-art real-time orbital state estimation. The noise statistics were kept constant throughout epochs to support a controlled robustness analysis. This approach enables a systematic evaluation of the model's effectiveness in regularizing the residual noise floor and reconstructing physcially consistent trajectories under average POD performance conditions, rather than in the presence of time-varying measurement anomalies. In addition, all derived orbital parameters are recomputed from these noisy inputs to ensure consistency. 


\subsection{Experiment Setup}

We have conducted four experiments to validate the proposed approach: (a) validation on data in ITRF and GCRS format, (b) validation on data with perturbed dataset, (c) Temporal analysis and out-of-distribution evaluations, and (d) Forecasting. The objective of the first two experiments is to estimate the future position and velocity, and find out the impact of the data format and noise. On the other hand, in the third experiment, we assess the model's temporal generalization, highlighting how accuracy evolves over increasing time gaps from the training period. In addition, the model's generalization capability (test time) on data collected from the SWARM-B satellite is validated, where the regression models are trained on data from the SWARM-A satellite. This experiment is set up to assess the performance of the models on data that comes from out-of-distribution. We term experiments (a), (b) and (c) as non-recursive analysis. Finally, in the fourth experiment (d), the forecasting or prediction capability of the model is validated on data collected from the SWARM-A satellite. The fourth experiment is conducted recursively.

\subsection{Evaluation Metric}
The Root Mean Squared Error (RMSE) is used as an evaluation metric to compare the performance of various ML and DL models. The position and velocity RMSE are calculated using the following expression: 
\begin{align}
    P_\mathrm{RMSE} =\sqrt{\frac{1}{T-1} \sum_{i=1}^{T-1} \left\lVert \mathbf{p}_{t_i+k} - \mathbf{p'}_{t_i+k} \right\rVert_2^2},
\end{align}

where $\mathbf{p}_{t_i+k} = \begin{bmatrix}
P^{X}_{t_i+k} & P^{Y}_{t_i+k} & P^{Z}_{t_i+k} \end{bmatrix}^{\top}$,
and $\mathbf{p'}_{t_i+k} = \begin{bmatrix} P'^{X}_{t_i+k} & P'^{Y}_{t_i+k} & P'^{Z}_{t_i+k} \end{bmatrix}^{\top}$. The velocity RMSE is computed as:

\begin{align}
    V_\mathrm{RMSE} =\sqrt{\frac{1}{T-1} \sum_{i=1}^{T-1} \left\lVert \mathbf{v}_{t_i+k} - \mathbf{v'}_{t_i+k} \right\rVert_2^2},
\end{align}

where $\mathbf{v}_{t_i+k} = \begin{bmatrix}
V^{X}_{t_i+k} & V^{Y}_{t_i+k} & V^{Z}_{t_i+k} \end{bmatrix}^{\top}$,
and $\mathbf{v'}_{t_i+k} = \begin{bmatrix} V'^{X}_{t_i+k} & V'^{Y}_{t_i+k} & V'^{Z}_{t_i+k} \end{bmatrix}^{\top}$. 

Here, $\lVert \cdot \rVert_2$ denotes the Euclidean norm and $T$ is the total number of observations.
$P_\mathrm{RMSE}$ is the position RMSE and $V_\mathrm{RMSE}$ is the velocity RMSE. On the other hand, $\mathbf{p'}_{t_i+k}$ and $\mathbf{v'}_{t_i+k}$ are the predicted position and velocity respectively at a timestamp $t_{i}+k$, and $\mathbf{p}_{t_i+k}$ and $\mathbf{v}_{t_i+k}$ are the ground truth position and velocity respectively at a timestamp, $t_{i}+k$. The error metrics reported in this study are computed with respect to the reference precise ephemeris. Therefore, the errors presented are interpreted as a measure of consistency with the reference trajectory, rather than a reflection of absolute orbit prediction accuracy.

\section{Results} \label{Results}

This section presents the evaluation of the proposed non-recursive orbit prediction framework under ideal and perturbed conditions. The performance of the ML/DL models is compared using standard evaluation metrics to assess their accuracy, robustness, and suitability for orbit prediction. The best-performing model is further utilized to assess its sensitivity to synthetically perturbed inputs. Temporal analysis is carried out to highlight how accuracy evolves over increasing time gaps from the training period. The model's generalization capability is also assessed using non-disturbed data from the Swarm-B satellite. Additionally, long-term recursive prediction results are provided to investigate error growth and temporal stability. 

\subsection{Orbit Prediction Validation in ITRF and GCRS} \label{ITRF}

\begin{figure}[ht]
    \centering
    \includegraphics[width=0.8\linewidth]{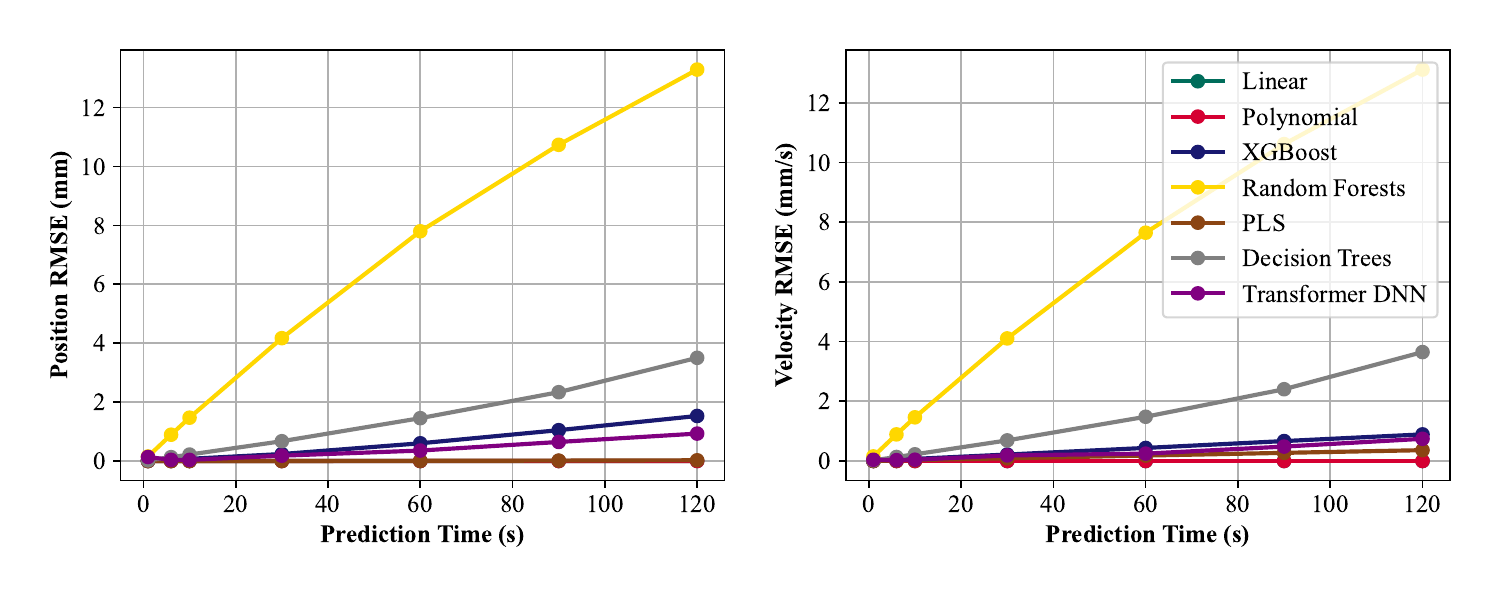}
    \caption{LEO SWARM-A satellite position RMSE (left) and velocity RMSE (right) of various ML/DL models for different prediction time intervals, computed relative to the reference precise ephemeris in ITRF-representation.}
    \label{fig:Figure_4}
\end{figure}

Figure \ref{fig:Figure_4} shows the performance evaluation of different ML/DL models in terms of RMSE when using the ITRF dataset. The PR model demonstrated significant performance overall compared to other models for both position RMSE (mm) and velocity RMSE (mm/s) of the LEO SWARM-A satellite. In position RMSE (left), the PR model obtained the lowest RMSE for different prediction intervals, followed by the LR, PLS, TDNN, XGBoost, DT, and RFR models. The position RMSE for the PR model is not visible in the plot, since the LR and PLS models remain close to the magnitude of the PR, as well as the magnitude of error for the RFR model being too high. In the case of velocity RMSE (right), the LR model performed better, followed by PR, PLS, TDNN, XGBoost, DT, and RFR models. Considering both position and velocity RMSE, PR model substantially outperformed by including the original input features as well as their squared and cubic terms. The PLS model also achieved better RMSE results as it derives the linear information from the input data and exhibits a high degree of stability as the prediction interval increases. While the TDNN model has outperformed tree-based methods, it remains sensitive to the length of the prediction interval. XGBoost and DT models exhibited higher RMSE values, reflecting increased sensitivity to input configuration. The RFR model consistently yielded the highest RMSE, indicating that the ensemble averaging of complex trees does not necessarily result in improved generalization for this regression task. The position and velocity trends show that errors increase gradually as the prediction interval increases. The performance evaluation in the ITRF frame indicates that the PR model with a third-degree polynomial exhibited the best RMSE in estimating the position and velocity of the SWARM-A satellite.

\begin{figure}[ht]
    \centering
    \includegraphics[width=0.8\linewidth]{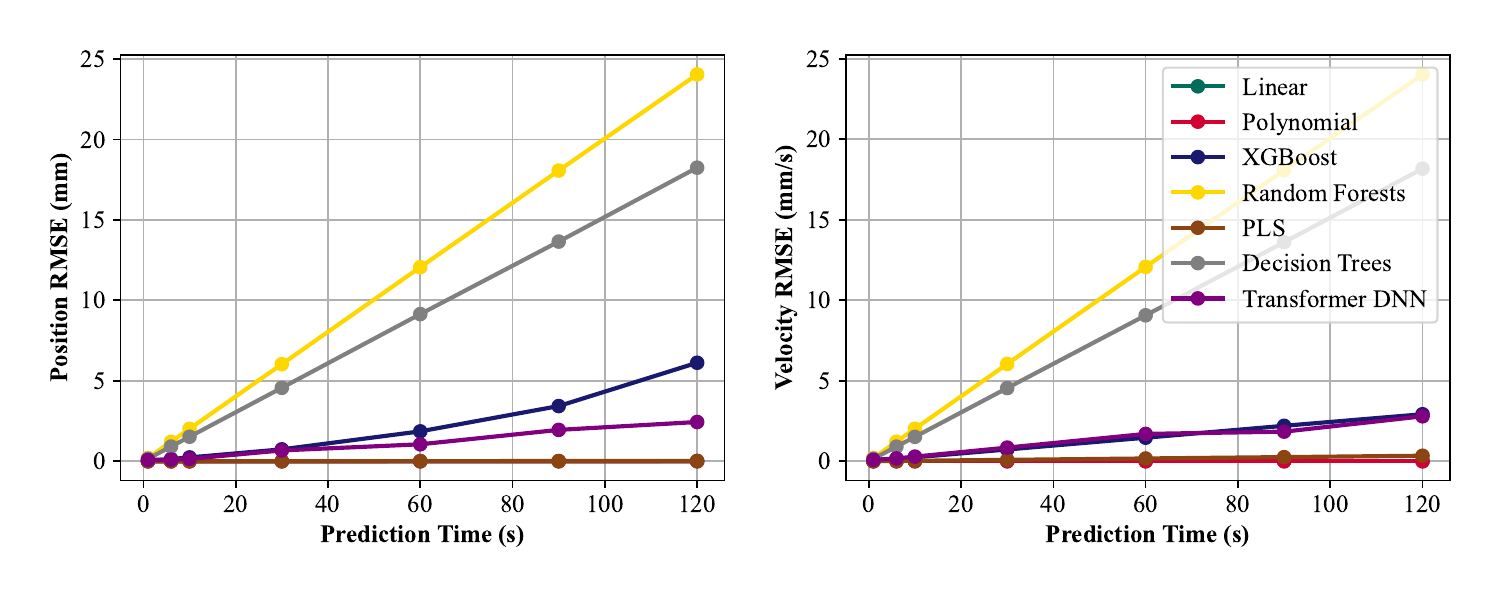}
    \caption{LEO SWARM-A satellite position RMSE (left) and velocity RMSE (right) of various ML/DL models for different prediction time intervals, computed relative to the reference precise ephemeris in GCRS-converted representation.}
    \label{fig:Figure_5}
\end{figure}

Figure \ref{fig:Figure_5} shows the performance evaluation of different ML/DL models in terms of RMSE when using the GCRS dataset. The LR model achieved the lowest RMSE for both position and velocity, followed by PR with a second-degree polynomial. PLS also showed consistently low RMSE and stable performance across prediction intervals. TDNN achieved competitive accuracy but slightly higher RMSE than regression-based approaches. The model reflects improved generalization when the input space is restricted to the kinematic variables (position and velocity). Among tree-based models, XGBoost outperformed DT and RFR, reflecting improved control over model variance through the boosting technique. DT achieved reasonable performance, whereas RFR revealed the highest RMSE, particularly for longer prediction intervals. Similar to ITRF, the results indicate that the ensemble averaging across multiple trees did not effectively mitigate the increased complexity after coordinate conversion. In line with the ITRF validation, RMSE trends for position and velocity were similar when converted to the GCRS format. 

The PR model is selected as the best-performing model in this study due to its robust and consistent performance. Among all evaluated approaches, the PR model consistently achieved the lowest position and velocity RMSE values, particularly when implemented with a third-degree polynomial in the ITRF representation. Although the LR model with 12 input parameters marginally outperformed the PR model in the GCRS frame, the RMSE values obtained by the PR model in the ITRF representation are lower than those achieved by other models, irrespective of their coordinate representation. This indicates that the PR model in the ITRF representation provides the most accurate and robust overall performance for this prediction task. Therefore, the subsequent analysis and its results will be based on the PR model in the ITRF representation.

\subsection{Model Artifacts and Accuracy} 
\begin{figure}[ht]
   \centering
   \includegraphics[width=\linewidth]{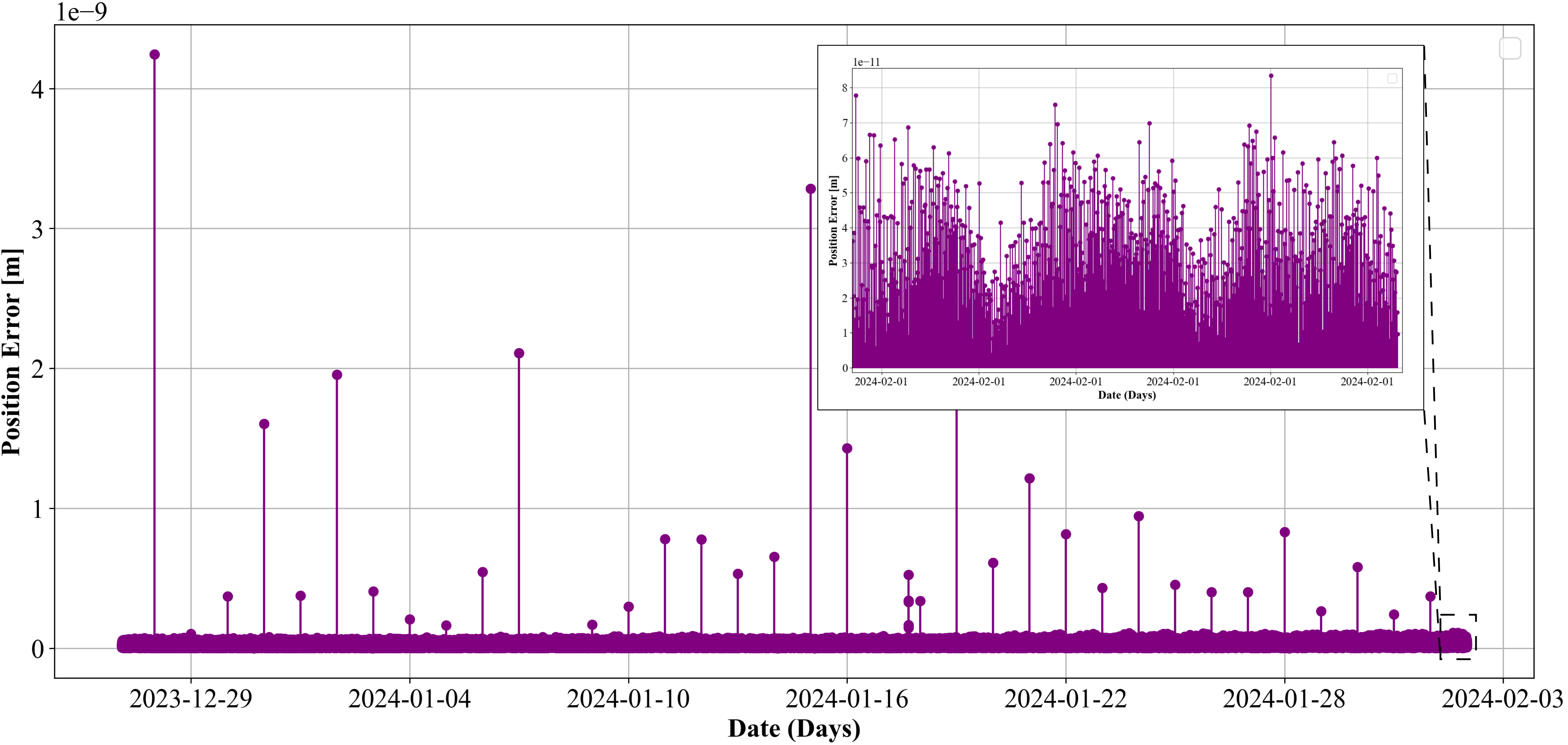}
   \caption{The element-wise (3-D distance) error between the actual positions and the predicted positions is shown for SWARM-A satellite test data points from 27/12/2023 to 01/02/2024, tested using PR model, with non-recursive predictions made at 10-second intervals. It can be seen from the figure that even the largest predicted distance falls under the sub-millimeter range. The zoomed figure illustrates the (3-D distance) error where the majority of points falls. However, it can be concluded that most of the 3-D position error magnitude reported in this study is coming from the large spikes.} 
   \label{fig:Figure_6}
\end{figure}

Figure \ref{fig:Figure_6} illustrates the instantaneous 3-D Euclidean position error, reflecting spatial separation between the predicted and actual satellite positions at each epoch. The zoomed view of the error distribution reveals that the majority of prediction errors are tightly clustered within the sub-millimeter range. It indicates a high level of local prediction accuracy for most instances. However, larger deviations are observed at the end of each day, i.e., at epoch 23:59:50. It corresponds to the independently fitted daily orbit solutions, appearing as spikes in the error magnitude. It occurs because each 24-hour SP3 file is processed independently, resulting in the final epoch of daily arc lacking subsequent observations within the same solution interval. 
When the predicted positions or velocities reconstructed based on the predicted offsets at this boundary, small inconsistencies are amplified and appear as isolated error spikes. To verify the source of these spikes, reconstruction was performed using the true offsets instead of the predicted offsets, which effectively eliminated the deviations maintaining near zero error. This further confirms that the observed spikes originate from small inconsistencies in the predicted offsets at the daily boundary rather than the ephemeris data itself. The spikes are visible, but their magnitudes remain small, indicating that the prediction errors are still tightly bounded. It impacted only on the visualization of the error but not the overall RMSE.

\begin{figure}[ht]
   \centering
   \includegraphics[width=0.9\linewidth]{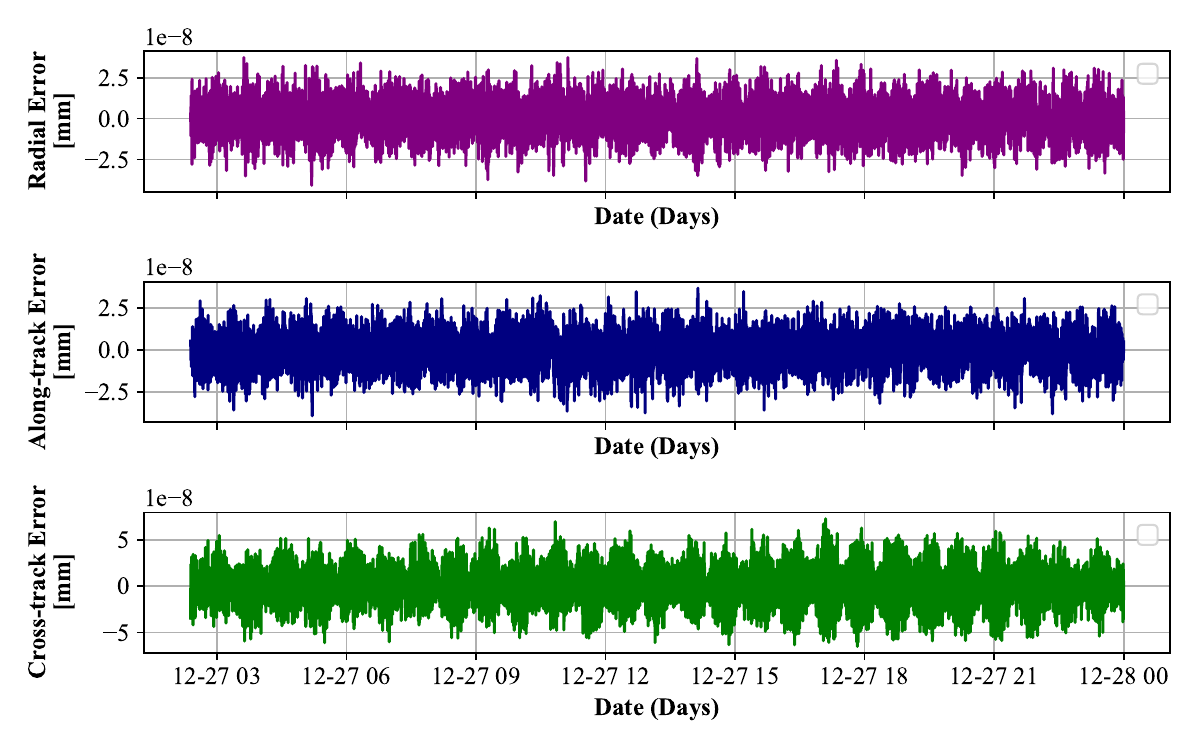}
   \caption{Position error in the radial, along-track, and cross-track components for a 22-hour test data segment from 27/12/2023 between 02:23:40 to 23:59:40 using polynomial regression, with non-recursive predictions made at 10-second intervals.}
   \label{fig:Figure_7}
\end{figure}

Figure \ref{fig:Figure_7} illustrates the position error in the radial, along-track, and cross-track (RAC) components for the 22-hour test data segment. Although the 123-days dataset was used for training and testing under the adopted train-test split, plotting error metrics for the entire test interval introduces boundary-related spikes that obscure the prediction behavior visualization as seen in Figure \ref{fig:Figure_6}. Therefore, for better visualization, the RAC error plot is illustrated using a representative continuous 22-hour segment of the test data, while all quantitative performance evaluations are conducted on the completed test dataset. It reveals consistently small and zero-mean residuals in all three components, reflecting a high degree of geometric consistency between the predicted and actual satellite states. The radial and along-track components remain close to zero with magnitudes on the order of $10^-8$ mm, demonstrating accurate range and phase alignment consistency between the predicted and true positions. The cross-track component shows a slightly increased variability while remaining confined within the order of magnitude. This indicates that the anticipated orbital plane is in close agreement with the true plane, with only small inclination-related residuals. Overall, the bounded and symmetric distribution of RAC errors indicates stable and well-balanced prediction performance across all orbital directions within the evaluated interval. 

\subsection{Orbit Prediction Validation with Perturbed Dataset} \label{Noise}
\begin{figure}[ht]
    \centering
    \includegraphics[width=0.75\linewidth]{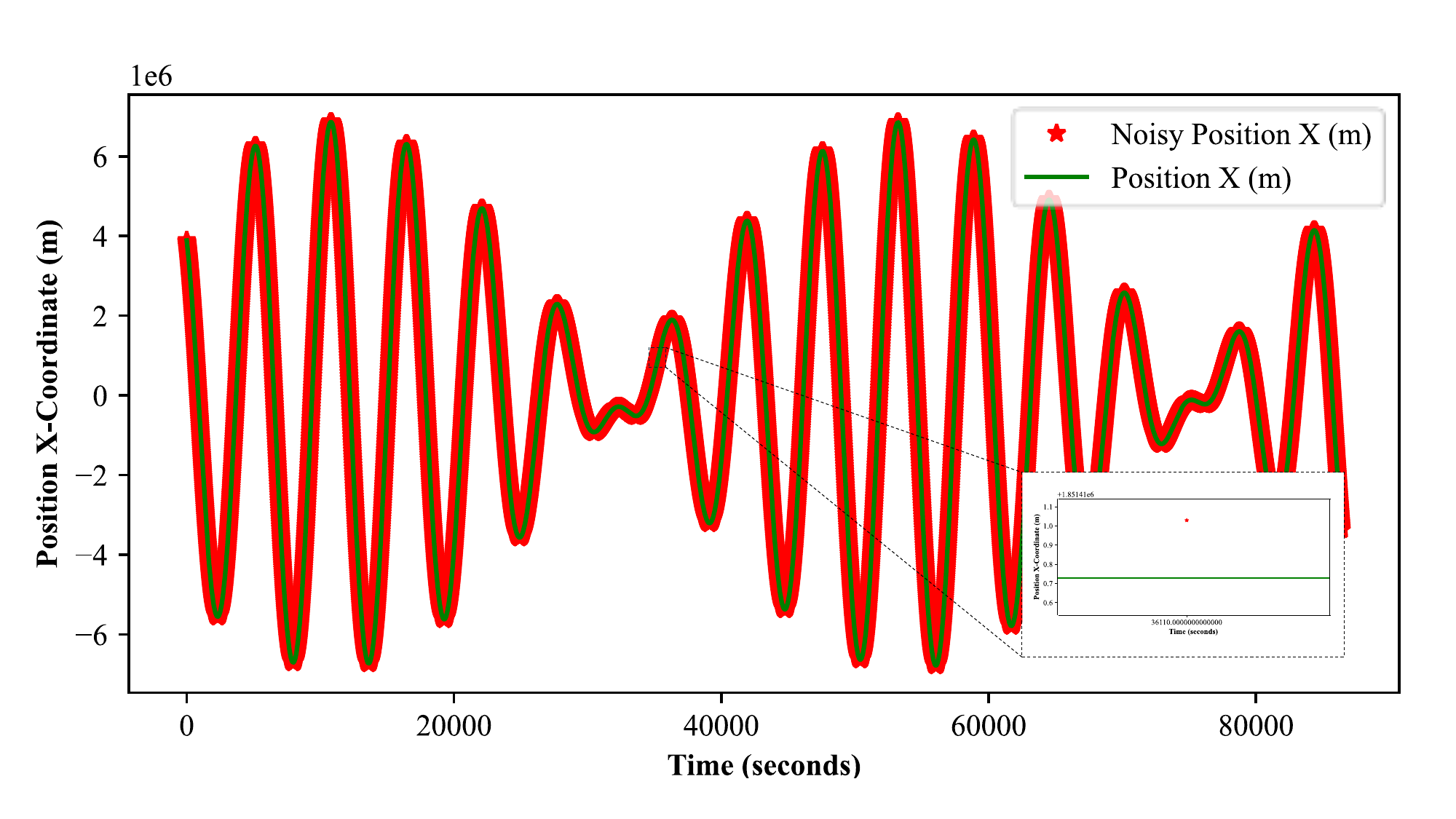}
    \caption{Comparison of perturbed and precise satellite trajectories over a 24-hour period at 10-second intervals along the X-coordinate. The perturbed positions denoted by red color are generated by adding zero-mean Gaussian noise to the corresponding precise ephemeris data in green color. The zoomed window highlights the magnitude of the injected residual noise floor relative to the precise orbital data point. }
     
    \label{fig:Figure_8}
\end{figure}

The performance of the PR model using perturbed input dataset is analyzed. The input features include perturbed positions and velocities augmented with orbital parameters to predict the offset between current perturbed state to the next actual state. Figure \ref{fig:Figure_8} illustrates the perturbed trajectories deviating from the corresponding precise orbit, while preserving the overall orbit structure. 
The prediction error remained bounded and exhibited limited sensitivity to the magnitude of the perturbation applied to the input state. The model does not propagate measurement-level fluctuations along the prediction intervals. Instead, it learns to relate perturbed observations to the corresponding clean orbital states, effectively suppressing residual state uncertainty during prediction. The performance observed aligns with a smoothing-type state estimation process, where perturbed observations are effectively regularized by learned dynamical constraints. As a result, stochastic fluctuations introduced at the input are mitigated, and the predicted trajectories remain consistent. The performance observed indicates that the accuracy of predictions is primarily governed by the inherent noise floor of the input state, rather than constraints in the learned orbital dynamics. A summary of the implemented PR model's prediction performance across different time intervals using the ideal and perturbed input data is provided in Table \ref{table:Table_3}.

\begin{table}[ht]
\fontsize{8}{12}\selectfont 
\rmfamily 
\small
\centering
\caption{Position and velocity Root Mean Square Error (RMSE) for different prediction intervals under non-recursive (one-step) prediction, evaluated under both ideal and perturbed input conditions. At each step, true states from the test dataset are provided as input, and errors are computed relative to the reference precise ephemeris, which has inherent centimeter-level 3-D position uncertainty.}
\label{table:Table_3}
\resizebox{\textwidth}{!}{%
\begin{tabular}{ccccccccc}
\hline
\rowcolor[rgb]{0.753,0.753,0.753}
&  & \multicolumn{7}{c}{\textbf{Prediction Interval (seconds)}} \\
\cline{3-9}
\rowcolor[rgb]{0.753,0.753,0.753}
\multirow{-2}{*}{\centering\textbf{Injected Noise Standard Deviation ($\sigma_P/\sigma_V$})} & \multirow{-2}{*}{\centering\textbf{*P/*V}} & \textbf{1} & \textbf{6} & \textbf{10} & \textbf{30} & \textbf{60} & \textbf{90} & \textbf{120} \\
\hline
& P\_RMSE (m) & 9.00E-12 & 2.89E-11 & 1.97E-11 & 3.03E-10 & 2.47E-09 & 8.29E-09 & 1.92E-08 \\
\multirow{-2}{*}{Ideal (noise-free) \& Derived Orbital Data} 
& V\_RMSE (m/s) & 7.83E-17 & 9.10E-17 & 1.25E-16 & 1.78E-16 & 4.92E-16 & 5.55E-16 & 7.63E-16 \\

\rowcolor[rgb]{0.753,0.753,0.753}
& P\_RMSE (m) & 2.66E-08 & 2.66E-08 & 2.68E-08 & 2.70E-08 & 2.73E-08 & 2.80E-08 & 3.16E-08 \\
\rowcolor[rgb]{0.753,0.753,0.753}
\multirow{-2}{*}{10 cm / 0.01 cm/s} 
& V\_RMSE (m/s) & 2.28E-08 & 2.63E-08 & 2.60E-08 & 2.50E-08 & 2.48E-08 & 2.46E-08 & 2.54E-08 \\

& P\_RMSE (m) & 5.32E-08 & 5.34E-08 & 5.35E-08 & 5.40E-08 & 5.46E-08 & 5.60E-08 & 5.71E-08 \\
\multirow{-2}{*}{20 cm / 0.02 cm/s}
& V\_RMSE (m/s) & 3.77E-08 & 5.43E-08 & 5.30E-08 & 5.12E-08 & 5.11E-08 & 5.16E-08 & 5.09E-08 \\

\rowcolor[rgb]{0.753,0.753,0.753}
& P\_RMSE (m) & 7.98E-08 & 8.01E-08 & 8.01E-08 & 8.06E-08 & 8.12E-08 & 8.30E-08 & 8.58E-08 \\
\rowcolor[rgb]{0.753,0.753,0.753}
\multirow{-2}{*}{30 cm / 0.03 cm/s}
& V\_RMSE (m/s) & 5.32E-08 & 8.03E-08 & 8.12E-08 & 7.69E-08 & 7.69E-08 & 7.74E-08 & 7.74E-08 \\

& P\_RMSE (m) & 1.06E-07 & 1.07E-07 & 1.07E-07 & 1.08E-07 & 1.11E-07 & 1.12E-07 & 1.15E-07 \\
\multirow{-2}{*}{40 cm / 0.04 cm/s}
& V\_RMSE (m/s) & 6.96E-08 & 1.02E-07 & 1.08E-07 & 1.04E-07 & 1.04E-07 & 1.04E-07 & 1.05E-07 \\
\hline   
\multicolumn{9}{c}{{*}P stands for position, and {*}V  denotes velocity.}
\end{tabular}
}
\end{table}
\vspace{-2em}
 
\vspace{18pt}
\subsection{Temporal Analysis}
\begin{figure}[ht]
    \centering
    \includegraphics[width=0.9\linewidth]{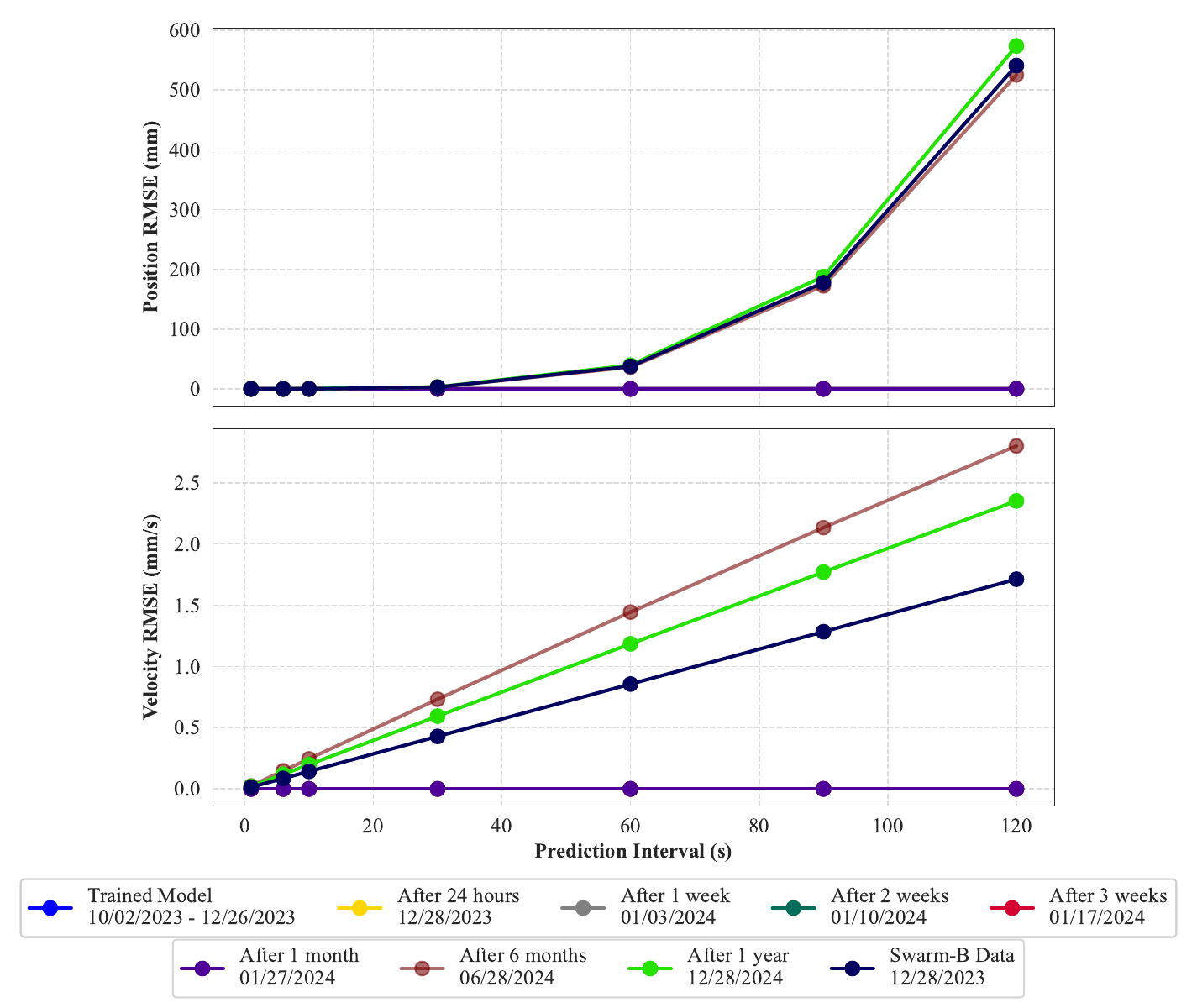}
    \caption{PR model's temporal analysis of non-recursive position and velocity predictions in terms of RMSE, showing how the accuracy evolves over increasing time gaps from the training period. SWARM-B satellite test data of 24 hours is also used to assess the performance of the trained model using external data.}
    \label{fig:Figure_9}
    \vspace{-1.5em}
\end{figure}

To determine the temporal robustness of the developed model, several tests were performed using trained model applied at increasing time gaps from the training window. The evaluations are performed on test data taken at increasing time gaps from the training period. Specifically, test inputs corresponding to precise orbital states from 1 day, 1 week, 2 weeks, 3 weeks, and 1 month. To evaluate the long-term applicability beyond the training window, additional experiments are carried out using precise 24-hour test datasets collected approximately 6 months and 1 year after the original training period. In these cases, the relevant trained model is applied to new test data, and the resulting prediction errors are assessed. 

To measure the performance of the model over time, Figure~\ref{fig:Figure_9} illustrates the RMSE for predicted satellite positions and velocities over different time gaps from the training window. The results demonstrate a clear and consistent trend in model performance as a function of temporal separation from the training window. The RMSE values for position and velocity closely align with those derived from the baseline model for test inputs from 1 day, 1 week, 2 weeks, 3 weeks and 1 month after the training period. The position and velocity error remains effectively unchanged. This highlights that the model maintains good predictive performance over time using non-recursive prediction approach with sub-millimeter level consistency with the reference solution. The learned orbital dynamics remain valid and stable for at least one month beyond the training window. The RMSE increases notably when applying the trained models to data acquired six months and one year after the training period. Position errors transition into the millimeter to centimeter range, while velocity errors exhibit errors in millimeter range relative to the reference ephemeris for different prediction intervals.

\subsubsection{Temporal Analysis with External Data}

To ensure cross-mission consistency, the same temporal evaluation procedure was replicated using independent, precise ephemeris data from the SWARM-B satellite. It is important to note that the models were not trained using SWARM-B satellite data. While this setup represents an ideal scenario with clean inputs, it provides insight into how the model’s predictive accuracy evolves. The temporal RMSE is shown in Figure~\ref{fig:Figure_9}. The evaluation of cross-mission consistency utilizing precise ephemeris data from the SWARM-B satellite further validates the robustness of the approach. Despite variations in satellite characteristics and mission characteristics, the model maintains comparable RMSE levels. Using 24-hour test data, a position RMSE of 0.00013 m is achieved for non-recursive next time-step predictions 10 seconds ahead. The RMSE increases as the prediction interval increases for non-recursive prediction. This verifies that the obtained mapping is not excessively tailored to a unique dataset, but it is capable of generalizing across similar LEO platforms.

\subsection{Forecasting}
\begin{figure}[ht]
    \centering 
    \includegraphics[width=0.9\linewidth]{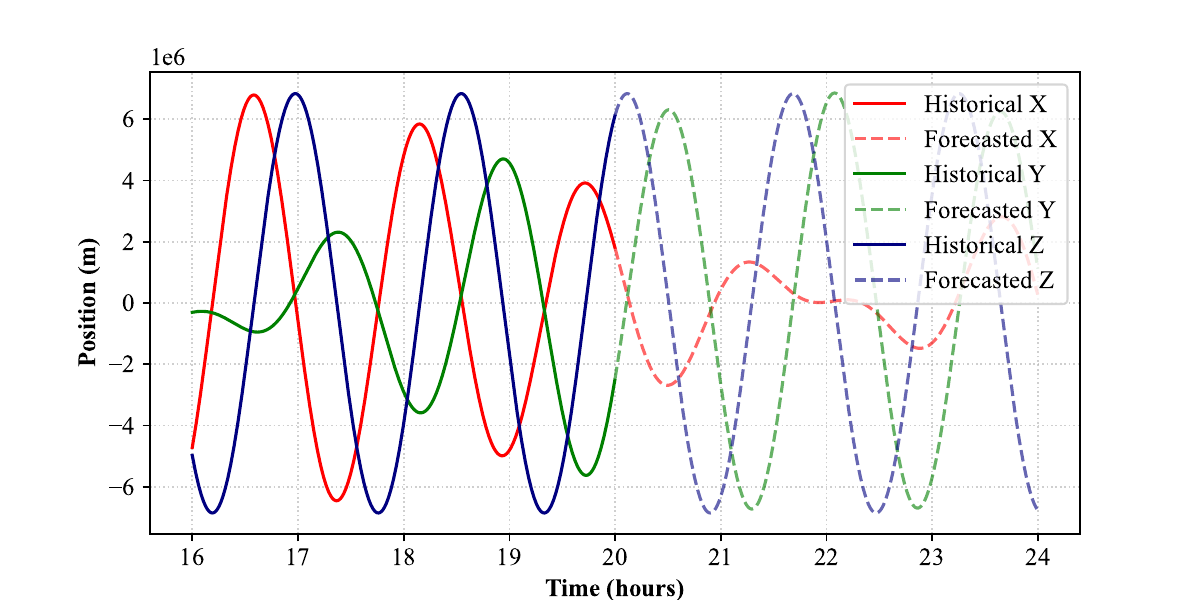}
    \caption{The forecasted 4 hours of data (dotted lines) are plotted against the test data or historical data (solid lines) for each axis. For better visualization, the test data of 4 hours and the prediction of 4 hours are considered.}
    \label{fig:Figure_10}
\end{figure}

Figure \ref{fig:Figure_10} shows the forecasted future positions or recursive orbit predictions based on PR model with 6-parameter input. In this setup, we removed one day (24 hours) of test data from the total 37 days at a 10-second interval. Therefore, the total number of data points removed is 8640 from the end of the SWARM-A satellite test data. The best-performing trained model, i.e., PR model with third degree polynomial in the ITRF-representation is employed to forecast the future positions and velocities. The offset prediction is performed iteratively. The next position and velocity are calculated using the predicted offsets. The computed position and velocity are used in the next iteration as input data to the trained model. This data separation approach has allowed us to compute forecasting errors easily and compare it with the ground truth. The 24-hour forecasting position RMSE is 0.000115 m, and the velocity RMSE is 0.000116 m, which represents the average deviation over the prediction interval. From the RMSE results, the overall RMS error based on recursive prediction is slightly higher than in the other experiments reported based on non-recursive prediction in Appendix A. However, it is still in the range of sub-millimeters. Though the setup is implemented with 24-hour forecasting, for better visualization, 4 hours of test data and 4 hours of forecasting is illustrated. 

\begin{figure}[ht]
    \centering 
    \includegraphics[width=0.9\linewidth]{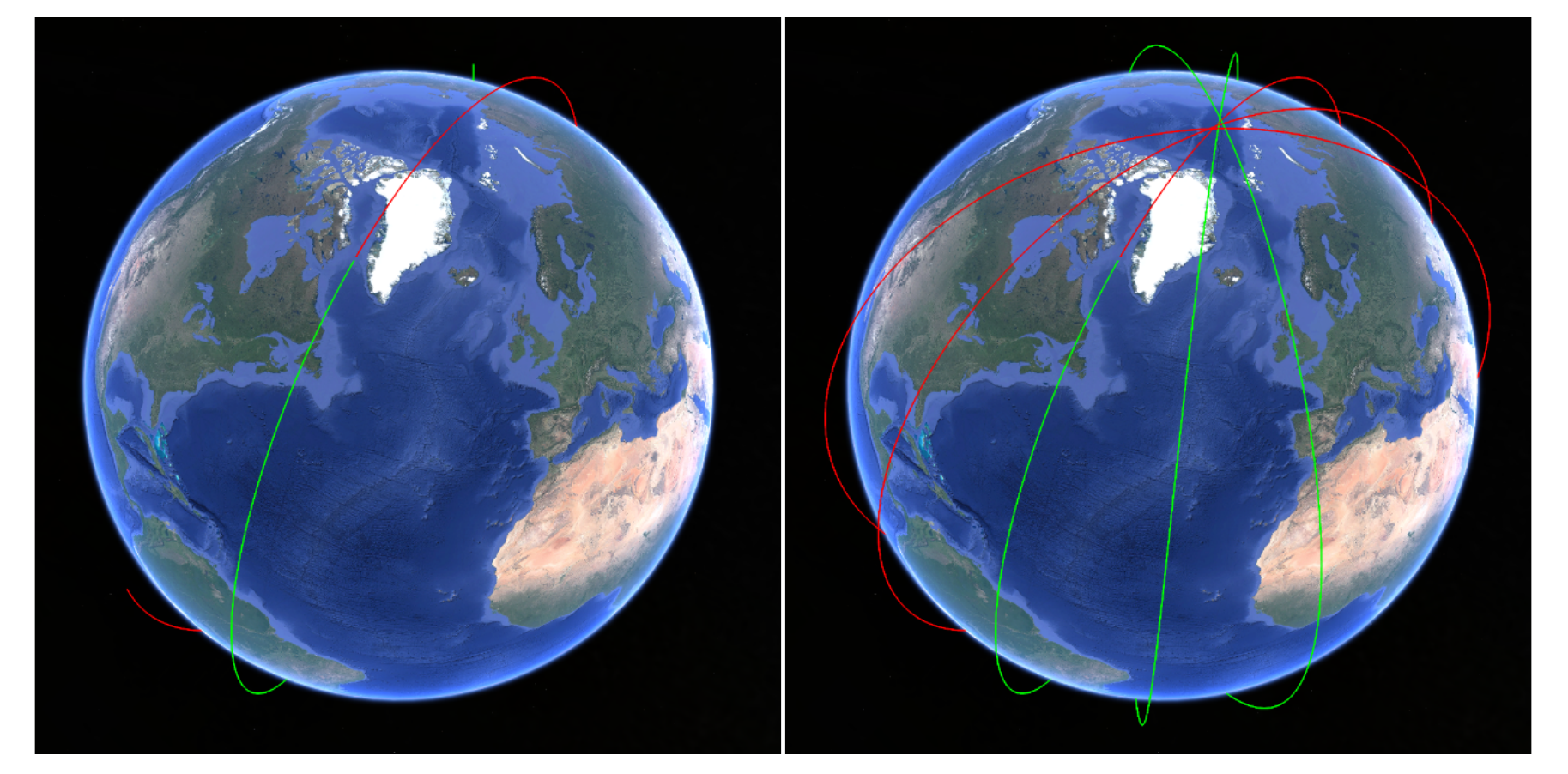}
    \caption{Geospatial visualization of the SWARM-A satellite orbital path illustrating the historical observations (green line) and recursive predictions (red line) using PR-model. The 150-minutes segment (left side) visualizes historical observations for 75 minutes and predicted trajectory for 75 minutes. An 8-hour segment (right side) visualizes historical observations for 4 hours and predicted trajectory for 4 hours.}
    \label{fig:Figure_11}
\end{figure}

Figure \ref{fig:Figure_11} illustrates the geospatial visualization of the SWARM-A satellite trajectory based on recursive prediction using PR-model. The left panel represents a 150-minute interval from 18:45:00 to 21:15:00 UTC. It includes 75 minutes of historical orbit (test) data followed by recursive prediction for 75 minutes. During this process, previously predicted states are fed back into the model to emulate autonomous orbit propagation. The right panel illustrates an 8-hour orbital segment, consisting of 4 hours of historical orbital data and 4 hours of predicted trajectory. It highlights the model's ability to maintain orbital continuity over extended prediction intervals. The predicted trajectory maintains high precision accuracy despite the recursive nature of the forecasting process. Thus, the offset-based prediction using PR-model effectively captures the underlying orbital dynamics of the SWARM-A satellite.

\begin{figure}[ht]
    \centering 
    \includegraphics[width=0.9\linewidth]{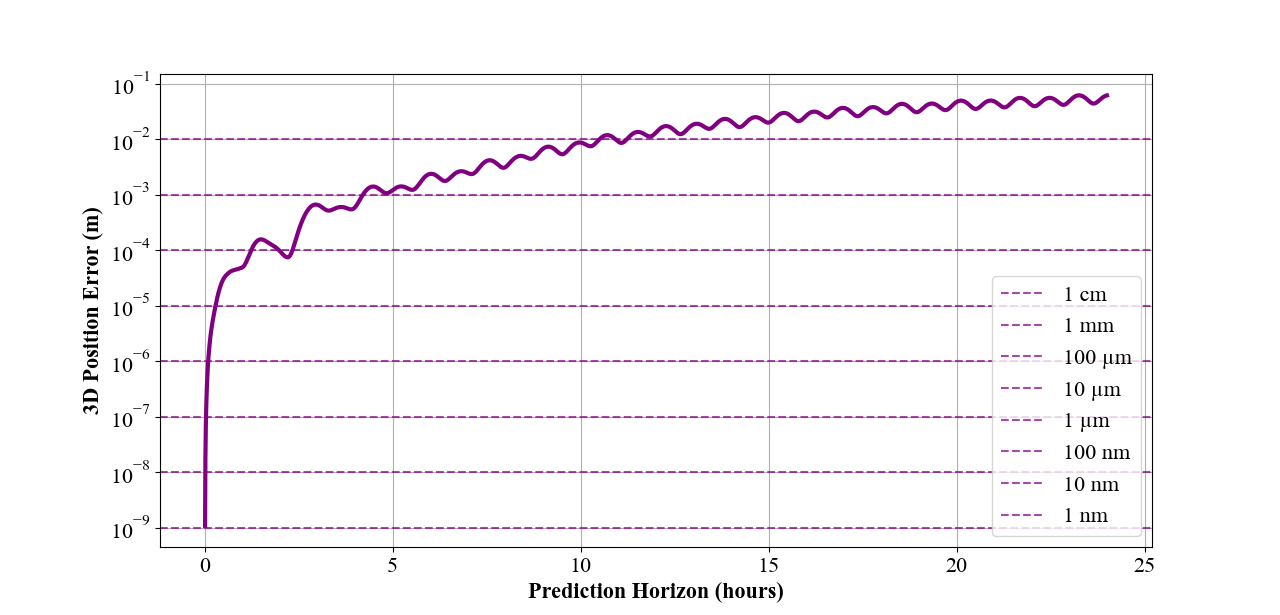}
    \caption{Temporal evolution of the 3-D position prediction error for the recursive orbit forecasting model. Horizontal dashed lines indicate the accuracy thresholds, illustrating the duration for which high-precision orbit prediction is maintained.}
    \label{fig:Figure_12}
\end{figure}

Figure \ref{fig:Figure_12} shows the temporal evolution of the 3-D position prediction error for the recursive orbit forecasting model, evaluated with respect to the reference precise ephemeris. The position error remains bounded and exhibits gradual growth with increasing prediction intervals. The results indicate that sub-millimeter-level consistency with the reference solution is maintained for approximately 4 hours and 20 minutes. The error gradually increases beyond this point, but centimeter-level agreement is preserved up to approximately 11 hours. The resulting 3-D position error deviation remained below 10 cm level when forecasting for 24 hours, representing maximum accumulated deviation at specific epoch and confirming stable long-term extrapolation of the reference orbit solution. This behavior highlights that the proposed approach is well suited for LEO orbit prediction where continuous access to updated precise ephemeris is not available.


\section{Ephemeris Design} \label{EphemerisDesign}

To check the feasibility of using the developed ML/DL models in realistic LEO-PNT systems, this section provides a potential ephemeris design. The structure of the ephemeris message aims to encode the outputs generated by the best-performing ML/DL model into a transmission-ready format. This format prioritizes precision, efficiency, and compatibility with onboard systems of the satellite. A bandwidth-efficient ephemeris message format was developed to operationalize these accurate orbit predictions in real-world systems. The field allocation and corresponding encoding parameters are summarized in Table \ref{table:Table_1}. This message achieves a total size of 302 bits, optimized for efficient transmission while preserving sub-millimeter level position and sub-microsecond timing precision. The message format includes several fields for transmitting clock, position, and velocity parameters. 

\begin{table}[ht]
\centering
\caption{Field allocation and encoding parameters for the proposed 302-bit ephemeris message format.}
\label{table:Table_1}
\resizebox{\textwidth}{!}{%
\begin{tblr}{
  colspec={X[1.5,l] X[1.2,c] X[1.5,c] X[1.5,c]  X[3.5,l]},
  width=\textwidth,
  row{even} = {white,font=\small},
  row{odd} = {bg=black!10,font=\small},
  row{1} = {bg=black!20,font=\bfseries\small},
  hline{Z} = {1pt,solid,black!60},
  rowsep=3pt,
  cell{1-Z}{1-5} = {c}, 
}
Field & Bits & Scale Factor & Range & Description \\
Preamble & 8 & 1 & 0-255 & Sync byte for message start. \\
Week No. & 10 & 1 & 0–1023 & GPS week number. \\
Clock & 17 & 10 s & (0– 1,310,710)  & Clock data reference time. Syncs ephemeris to GPS time in 10-second steps. \\
Clock Bias & 22 & 125 ns & ±0.125 s & Satellite clock error from GPS system time. \\
Clock Drift & 18 & 62.5 ns/s & ±1.024 ms/s & Rate of change of satellite clock bias \\
Position X/Y/Z & 38 x 3 & 0.0001 m & ±8,000 km & Satellite coordinates in ITRF frame. \\
Velocity Vx/Vy/Vz & 28 x 3 & 0.0001 m/s & ±8,000 m/s & Velocity \\
Health & 5 & – & 0–31 & Indicates satellite operational status. \\
CRC-24Q & 24 & — & — & 24-bit checksum for message integrity.\\
\end{tblr}
}
\end{table}

In the developed ephemeris, the position and velocity fields are prioritized due to their critical role in the satellite orbit propagation. Each position component (X, Y, Z) requires 38 bits, enabling a resolution of 0.0001 meters over the 8000 km range, suitable for LEO satellites operating near 500 km altitude. The high resolution ensures that even subtle orbital changes, such as those caused by atmospheric drag or gravitational anomalies, are accurately tracked and encoded. Velocity components are encoded with 28 bits each, providing 0.0001 m/s resolution across 8000 m/s, which covers typical orbital velocities of the SWARM-A satellite. To support high-precision timing needs, clock parameters were tightly encoded. A 22-bit field is used to represent the satellite's clock bias, with a resolution of 125 nanoseconds per unit. In addition, an 18-bit field is allocated for the clock drift, capturing the rate at which the satellite clock deviates over time. This field has a 62.5 ns/s resolution, enabling the system to track changes in clock bias with high sensitivity. Such high-resolution encoding ensures precise time synchronization, which is crucial for GNSS-based applications. Time tagging is efficiently managed using a 10-bit GPS week number along with a 17-bit clock field. The clock is quantized in 10-second intervals, allowing for precise time referencing throughout the full GPS cycle. This provides a balance between resolution and data size, supporting accurate orbit and timing applications while minimizing bandwidth usage. In order to safeguard the transmitted data, a 24-bit CRC-24Q checksum is appended, ensuring robust error detection and message integrity during transmission.

\begin{figure}[ht]
    \centering
    \includegraphics[width=\linewidth]{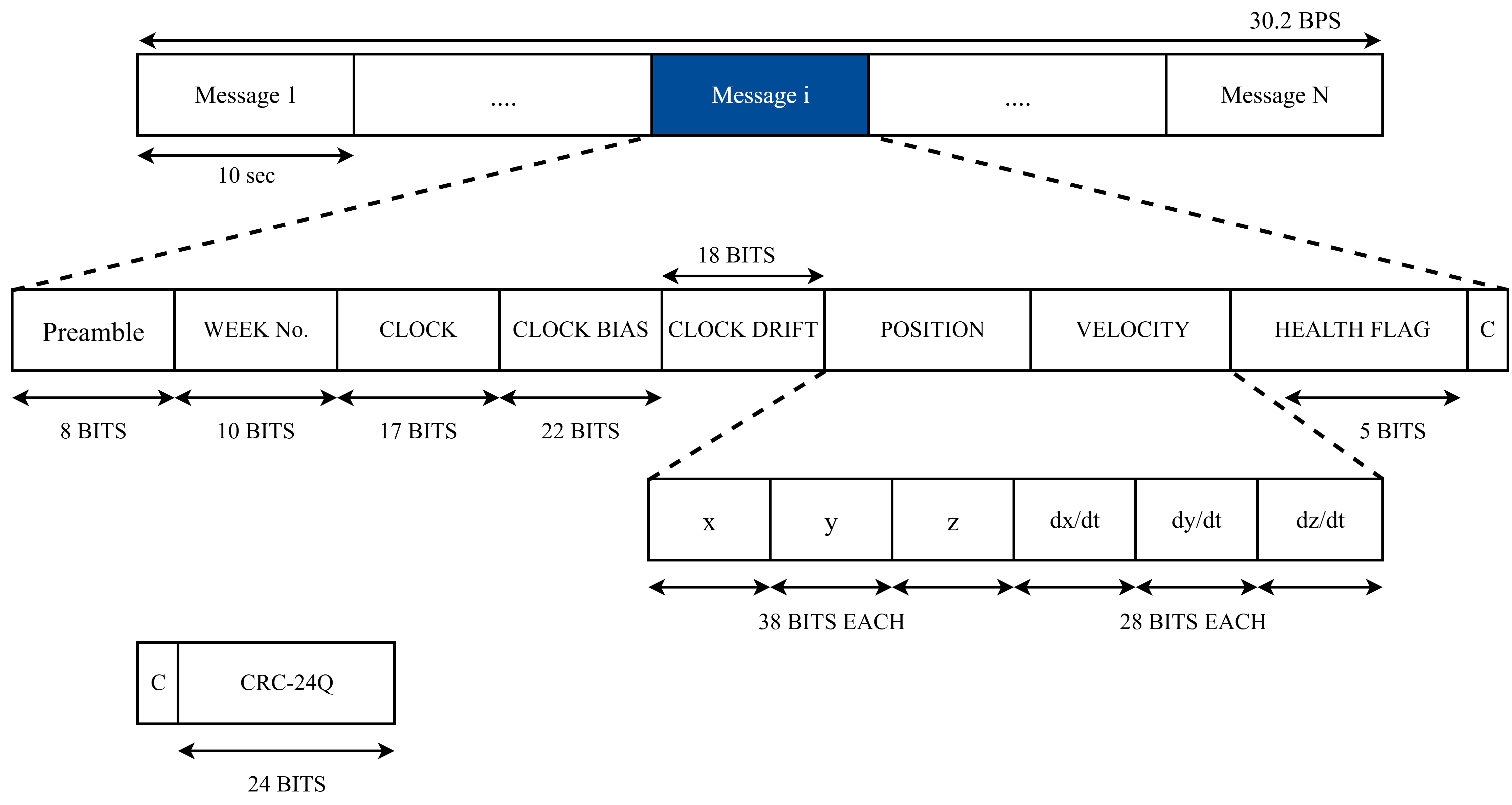}
    \caption{Structure of the proposed navigation message.}
    \label{fig:Figure_2}
\end{figure}

Figure \ref{fig:Figure_2} illustrates the structure of the proposed message format, highlighting how each 10-second frame carries the 302-bit message along with header and CRC fields. In addition, the figure elaborates on the internal composition of the entire 302-bit ephemeris message. Specifically, it details the sequential arrangement of the different fields within the transmission frame, including satellite state parameters and the integrity check field. This structured layout ensures that each frame delivers a concise yet highly accurate representation of the satellite's state at each transmission interval.     

The ephemeris format enables flexible downlink strategies suited for satellite mission scenarios. The bit-rate requirements for various transmission intervals are shown in Table \ref{table:Table_2}. The data rate scales efficiently with the transmission frequency. A 1 Hz broadcast requires 302 bps, while an interval of once per minute lowers the bandwidth requirement. Given the ephemeris message structured for transmission every 10 seconds at 30.2 bps rate, the models are trained and evaluated in alignment with this prediction interval, which acts as the standard for performance analysis. However, to gain insights into the model's robustness and sensitivity, Table \ref{table:Table_2} shows the transmitted rates considered in our investigations across different time intervals.


\begin{table}[htb]
\centering
\caption{Transmission bitrate requirements for different ephemeris broadcast intervals.}
\label{table:Table_2}
\resizebox{\textwidth}{!}{%
\begin{tblr}{
  colspec={X[c]X[c]},
  width=\textwidth,
  row{even} = {white,font=\small},
  row{odd} = {bg=black!10,font=\small},
  row{1} = {bg=black!20,font=\bfseries\small},
  hline{Z} = {1pt,solid,black!60},
  rowsep=3pt,
  cell{1-Z}{1} = {c},
}
Transmission Rate & Bitrate (bps) \\
1 message / second & 302 \\
1 message / 10 seconds & 30.2 \\
1 message / 30 seconds & 10.06 \\
1 message / 60 seconds & 5.03 \\
\end{tblr}
}
\end{table}

\section{Discussion and Conclusion} \label{Conclusion} 

The study presented \textit{SOPEG} based on evaluating various ML/DL models for LEO SWARM-A satellite orbit prediction using precise post-processed ephemeris data. The models are trained using standardized input features such as position and velocity, as well as derived orbital parameters including acceleration, eccentricity, semi-major axis, and inclination. The performance was initially evaluated under ideal conditions, utilizing noise-free and precise ephemeris data. Based on the offset learning between the consecutive points at predetermined time intervals, the proposed method enabled reliable non-recursive prediction. The comparison of different ML/DL models demonstrated that third-degree polynomial regression in the ITRF outperformed other models such as LR, PLS, TDNN, XGBoost, DT, and RFR. The coordinate transformation to GCRS introduced further noise or distortions, which degraded the prediction accuracy. Therefore, the PR model in the ITRF representation with a third-degree polynomial served as the best-performing model in terms of accuracy and stability. 

Following the model selection, the performance of the PR model is analyzed using a perturbed dataset. It is carried out by introducing an additive Gaussian noise to simulate the residual state uncertainties inherent in high-grade space-borne GNSS receivers. The resulting prediction errors demonstrated a consistent dependency with the magnitude of the perturbation applied at the input state. The model exhibited notable resilience to this residual noise floor, with prediction errors increasing as the perturbation level of input increases to the upper-bound levels. Temporal validation confirms that the position and velocity error remain effectively unchanged when compared with results obtained under ideal conditions. The PR model maintains good predictive performance with sub-millimeter level accuracy when tested with data collected one month beyond the training window. The RMSE increases notably when applying the trained models to data acquired six months and one year after the training period. The evaluation of cross-mission consistency utilizing data from the SWARM-B satellite further validates the robustness of the approach. Despite variations in satellite characteristics and mission characteristics, the model maintains comparable RMSE levels.  

Based on the extensive next-time step prediction analysis and the consistent performance observed across all evaluation scenarios, the PR model is employed to predict future positions and velocities. For 24-hour prediction, the position RMS error obtained is 0.000115 m, and the velocity RMS error is 0.000116 m, computed with respect to the reference precise ephemeris. It represents the average deviation over the prediction interval.  In addition, the temporal evolution of the 3-D position prediction error for the recursive orbit forecasting model shows that millimeter-level consistency with the reference solution is maintained for approximately 4 hours, 20 minutes. Centimeter-level agreement is preserved when the orbit is predicted for approximately 11 hours. Upon extending to 24-hours, the resulting 3-D position error deviation remained below 10 cm level, representing the maximum accumulated deviation at specific epoch. These error values represent relative consistency with the reference ephemeris rather than absolute orbit determination accuracy. The behavior highlights that the proposed PR model-based forecasting is well-suited for reliable LEO propagation. The PR model was also used to reconstruct future satellite states, forming the basis of the proposed ephemeris message format. Due to the operational constraints of onboard systems in the LEO satellites, an efficient and compact ephemeris structure was developed. With a total message size of 302 bits, the message format encodes the position and velocity vectors with millimeter-level resolution. The ephemeris design ensures suitability for low-bandwidth communication and real-time broadcast. By integrating data-driven prediction with an effective transmission formatting architecture, \textit{SOPEG} provides a feasible alternative to LEO-PNT systems and physics-based orbit prediction methods.

\section*{Acknowledgments}
This work was supported by the Jane and Aatos Erkko Foundation (JAES) and by the Technology Industries Finland 100-year Foundation in the INCUBATE project. It was also supported by the EU Interreg Aurora and the Regional Council of Lapland in the TRUST project. F.S. Prol acknowledges the support of the Research Council of Finland through the project 'Exploring the Upper Limits of the Ionosphere' (EULI), under decision number 362096.

\section*{Conflict of Interest}
No conflict of interest.

\nocite{*}

\bibliographystyle{unsrtnat}
\bibliography{references}

\clearpage
\newpage    
\section*{Appendix A} \label{Appendix}
In this section, we reported all the RMS error results for the different ML/DL models based on the type of coordinate representation as well as the number of input parameters. 

\begin{table}[ht]
\small
\centering
\caption{RMS error for different ML/DL models under non-recursive approach when using ITRF representation and six input parameters (3-D positions and velocities).}
\label{table:Table_4}
\resizebox{\textwidth}{!}{%
\begin{tabular}{ccccccccc}
\hline 
\rowcolor[rgb]{0.753,0.753,0.753}
\multicolumn{4}{c}{\textbf{Data Format: ITRF}}  & \multicolumn{4}{c}{\textbf{Input Parameters: 6}} & \\
\cline{1-9}
\rowcolor[rgb]{0.753,0.753,0.753}
&  & \multicolumn{7}{c}{\textbf{Prediction Interval (seconds)}} \\
\cline{3-9}
\rowcolor[rgb]{0.753,0.753,0.753}
\multirow{-2}{*}{\centering\textbf{Method}} & \multirow{-2}{*}{\centering\textbf{*P/*V}} &\textbf{1} & \textbf{6} & \textbf{10} & \textbf{30} & \textbf{60} & \textbf{90} & \textbf{120} \\
\hline

& P\_RMSE (m)   & 1.43E-11 & 4.00E-10 & 1.11E-09 & 9.96E-09 & 3.97E-08 & 8.89E-08 & 1.57E-07 \\
\multirow{-2}{*}{Polynomial Regression} 
& V\_RMSE (m/s) & 2.00E-08 & 1.20E-07 & 2.00E-07 & 5.99E-07 & 1.19E-06 & 1.77E-06 & 2.34E-06 \\

\rowcolor[rgb]{0.753,0.753,0.753}
& P\_RMSE (m)   & 1.69E-09 & 6.08E-08 & 1.69E-07 & 1.52E-06 & 6.07E-06 & 1.36E-05 & 2.42E-05 \\
\rowcolor[rgb]{0.753,0.753,0.753}
\multirow{-2}{*}{Linear Regression} 
& V\_RMSE (m/s) & 3.05E-06 & 1.83E-05 & 3.05E-05 & 9.13E-05 & 1.82E-04 & 2.73E-04 & 3.63E-04 \\

& P\_ RMSE (m)   & 3.07E-03 & 3.96E-05 & 3.92E-05 & 1.72E-04 & 4.41E-04 & 7.03E-04 & 7.59E-04 \\
\multirow{-2}{*}{Set Transformer} 
& V\_RMSE (m/s) & 2.54E-03 & 4.32E-05 & 4.01E-05 & 2.02E-04 & 3.45E-04 & 6.07E-04 & 8.18E-04 \\
      
\rowcolor[rgb]{0.753,0.753,0.753}
& P\_RMSE (m)   & 1.69E-09 & 6.08E-08 & 1.69E-07 & 1.52E-06 & 6.07E-06 & 1.36E-05 & 2.42E-05 \\
\rowcolor[rgb]{0.753,0.753,0.753}
\multirow{-2}{*}{PLS Regression}
& V\_RMSE (m/s) & 3.05E-06 & 1.83E-05 & 3.05E-05 & 9.13E-05 & 1.82E-04 & 2.73E-04 & 3.63E-04 \\
      
& P\_RMSE (m)   & 7.36E-06 & 4.40E-05 & 7.35E-05 & 2.34E-04 & 5.54E-04 & 9.53E-04 & 1.42E-03 \\
\multirow{-2}{*}{XGBoost Regression} 
& V\_RMSE (m/s) & 1.37E-05 & 8.28E-05 & 1.40E-04 & 4.39E-04 & 9.60E-04 & 1.55E-03 & 2.25E-03 \\
       
\rowcolor[rgb]{0.753,0.753,0.753}
& P\_RMSE (m)   & 2.18E-05 & 1.31E-04 & 2.19E-04 & 6.72E-04 & 1.45E-03 & 2.34E-03 & 3.50E-03 \\
\rowcolor[rgb]{0.753,0.753,0.753}
\multirow{-2}{*}{Decision Trees} 
& V\_RMSE (m/s) & 2.25E-05 & 1.35E-04 & 2.24E-04 & 6.91E-04 & 1.48E-03 & 2.40E-03 & 3.65E-03 \\

& P\_RMSE (m)   & 1.54E-04 & 9.04E-04 & 1.50E-03 & 4.37E-03 & 8.56E-03 & 1.26E-02 & 1.67E-02 \\
\multirow{-2}{*}{Random Forests Regression} 
& V\_RMSE (m/s) & 1.56E-04 & 9.05E-04 & 1.50E-03 & 4.35E-03 & 8.51E-03 & 1.24E-02 & 1.66E-02 \\
\hline   
\multicolumn{9}{c}{{*}P stands for position, and {*}V  denotes velocity.}
\end{tabular}
}
\end{table}

\begin{table}[ht]
\small
\centering
\caption{RMS error for different ML/DL models under non-recursive approach when using ITRF representation and twelve input parameters (3-D positions, velocities and derived orbital parameters).}
\label{table:Table_5}
\resizebox{\textwidth}{!}{%
\begin{tabular}{ccccccccc}
\hline 
\rowcolor[rgb]{0.753,0.753,0.753}
\multicolumn{4}{c}{\textbf{Data Format: ITRF}}  & \multicolumn{4}{c}{\textbf{Input Parameters: 12}} & \\
\cline{1-9}
\rowcolor[rgb]{0.753,0.753,0.753}
&  & \multicolumn{7}{c}{\textbf{Prediction Interval (seconds)}} \\
\cline{3-9}
\rowcolor[rgb]{0.753,0.753,0.753}
\multirow{-2}{*}{\centering\textbf{Method}} & \multirow{-2}{*}{\centering\textbf{*P/*V}} &\textbf{1} & \textbf{6} & \textbf{10} & \textbf{30} & \textbf{60} & \textbf{90} & \textbf{120} \\
\hline

& P\_RMSE (m) & 9.00E-12 & 2.89E-11 & 1.97E-11 & 3.03E-10 & 2.47E-09 & 8.29E-09 & 1.92E-08 \\
\multirow{-2}{*}{Polynomial Regression} 
& V\_RMSE (m/s) & 7.83E-17 & 9.10E-17 & 1.25E-16 & 1.78E-16 & 4.92E-16 & 5.55E-16 & 7.63E-16 \\

\rowcolor[rgb]{0.753,0.753,0.753}
& P\_RMSE (m) & 9.03E-12 & 1.50E-10 & 6.83E-10 & 1.84E-08 & 1.47E-07 & 4.92E-07 & 1.16E-06 \\
\rowcolor[rgb]{0.753,0.753,0.753}
\multirow{-2}{*}{Linear Regression} 
& V\_RMSE (m/s) & 8.12E-17 & 7.94E-17 & 7.96E-17 & 1.13E-16 & 2.25E-16 & 1.15E-16 & 2.23E-16 \\

& P\_RMSE (m) & 1.36E-04 & 3.78E-05 & 3.79E-05 & 1.81E-04 & 3.55E-04 & 6.46E-04 & 9.31E-04 \\
\multirow{-2}{*}{Set Transformer} 
& V\_RMSE (m/s) & 4.15E-05 & 2.88E-05 & 4.33E-05 & 1.87E-04 & 2.47E-04 & 4.83E-04 & 7.44E-04 \\

\rowcolor[rgb]{0.753,0.753,0.753}
& P\_RMSE (m) & 4.13E-06 & 2.83E-05 & 5.18E-05 & 2.27E-04 & 6.71E-04 & 1.33E-03 & 2.21E-03 \\
\rowcolor[rgb]{0.753,0.753,0.753}
\multirow{-2}{*}{PLS Regression}
& V\_RMSE (m/s) & 1.03E-04 & 6.19E-04 & 1.03E-03 & 3.09E-03 & 6.18E-03 & 9.26E-03 & 1.23E-02 \\

& P\_RMSE (m) & 7.35E-06 & 4.43E-05 & 7.42E-05 & 2.37E-04 & 6.02E-04 & 1.05E-03 & 1.53E-03 \\
\multirow{-2}{*}{XGBoost Regression} 
& V\_RMSE (m/s) & 7.25E-06 & 4.31E-05 & 7.15E-05 & 2.17E-04 & 4.38E-04 & 6.68E-04 & 8.92E-04 \\

\rowcolor[rgb]{0.753,0.753,0.753}
& P\_RMSE (m) & 2.18E-05 & 1.31E-04 & 2.19E-04 & 6.78E-04 & 1.52E-03 & 2.41E-03 & 3.63E-03 \\
\rowcolor[rgb]{0.753,0.753,0.753}
\multirow{-2}{*}{Decision Trees} 
& V\_RMSE (m/s) & 2.24E-05 & 1.34E-04 & 2.25E-04 & 6.88E-04 & 1.47E-03 & 2.37E-03 & 3.60E-03 \\

& P\_RMSE (m) & 1.53E-04 & 8.92E-04 & 1.47E-03 & 4.17E-03 & 7.80E-03 & 1.07E-02 & 1.33E-02 \\
\multirow{-2}{*}{Random Forests Regression} 
& V\_RMSE (m/s) & 1.54E-04 & 8.92E-04 & 1.46E-03 & 4.11E-03 & 7.65E-03 & 1.06E-02 & 1.31E-02 \\
\hline
\multicolumn{9}{c}{{*}P stands for position, and {*}V  denotes velocity.}
\end{tabular}
}
\end{table}

\clearpage

\begin{table}[ht]
\small
\centering
\caption{RMS error for different ML/DL models under non-recursive approach when using GCRS representation and six input parameters (3-D positions and velocities).}
\label{table:Table_6}
\resizebox{\textwidth}{!}{%
\begin{tabular}{ccccccccc}
\hline 
\rowcolor[rgb]{0.753,0.753,0.753}
\multicolumn{4}{c}{\textbf{Data Format: GCRS}}  & \multicolumn{4}{c}{\textbf{Input Parameters: 6}} & \\
\cline{1-9}
\rowcolor[rgb]{0.753,0.753,0.753}
&  & \multicolumn{7}{c}{\textbf{Prediction Interval (seconds)}} \\
\cline{3-9}
\rowcolor[rgb]{0.753,0.753,0.753}
\multirow{-2}{*}{\centering\textbf{Method}} & \multirow{-2}{*}{\centering\textbf{*P/*V}} &\textbf{1} & \textbf{6} & \textbf{10} & \textbf{30} & \textbf{60} & \textbf{90} & \textbf{120} \\
\hline

& P\_RMSE (m)   & 9.89E-10 & 3.56E-08 & 9.89E-08 & 8.89E-07 & 3.55E-06 & 7.98E-06 & 1.41E-05 \\
\multirow{-2}{*}{Polynomial Regression} 
& V\_RMSE (m/s) & 1.78E-06 & 1.07E-05 & 1.78E-05 & 5.33E-05 & 1.06E-04 & 1.59E-04 & 2.11E-04 \\

\rowcolor[rgb]{0.753,0.753,0.753}
& P\_RMSE (m)   & 1.59E-09 & 5.74E-08 & 1.59E-07 & 1.43E-06 & 5.73E-06 & 1.29E-05 & 2.29E-05 \\
\rowcolor[rgb]{0.753,0.753,0.753}
\multirow{-2}{*}{Linear Regression} 
& V\_RMSE (m/s) & 2.87E-06 & 1.72E-05 & 2.87E-05 & 8.60E-05 & 1.72E-04 & 2.57E-04 & 3.42E-04 \\

& P\_ RMSE (m)   & 8.40E-05 & 1.04E-04 & 1.50E-04 & 6.73E-04 & 1.05E-03 & 1.95E-03 & 2.44E-03 \\
\multirow{-2}{*}{Set Transformer} 
& V\_RMSE (m/s) & 8.90E-05 & 1.74E-04 & 2.88E-04 & 8.47E-04 & 1.70E-03 & 1.84E-03 & 2.79E-03 \\

\rowcolor[rgb]{0.753,0.753,0.753}
& P\_RMSE (m)   & 1.59E-09 & 5.74E-08 & 1.59E-07 & 1.43E-06 & 5.73E-06 & 1.29E-05 & 2.29E-05 \\
\rowcolor[rgb]{0.753,0.753,0.753}
\multirow{-2}{*}{PLS Regression}
& V\_RMSE (m/s) & 2.87E-06 & 1.72E-05 & 2.87E-05 & 8.60E-05 & 1.72E-04 & 2.57E-04 & 3.42E-04 \\
      
& P\_RMSE (m)   & 2.56E-05 & 1.49E-04 & 2.47E-04 & 7.72E-04 & 1.82E-03 & 3.37E-03 & 5.35E-03 \\
\multirow{-2}{*}{XGBoost Regression} 
& V\_RMSE (m/s) & 2.59E-05 & 1.51E-04 & 2.49E-04 & 7.85E-04 & 1.90E-03 & 3.45E-03 & 5.53E-03 \\
       
\rowcolor[rgb]{0.753,0.753,0.753}
& P\_RMSE (m)   & 1.52E-04 & 9.12E-04 & 1.52E-03 & 4.56E-03 & 9.11E-03 & 1.36E-02 & 1.83E-02 \\
\rowcolor[rgb]{0.753,0.753,0.753}
\multirow{-2}{*}{Decision Trees} 
& V\_RMSE (m/s) & 1.52E-04 & 9.13E-04 & 1.52E-03 & 4.56E-03 & 9.14E-03 & 1.37E-02 & 1.82E-02 \\
    
& P\_RMSE (m)   & 2.03E-04 & 1.21E-03 & 2.02E-03 & 6.03E-03 & 1.21E-02 & 1.81E-02 & 2.40E-02 \\
\multirow{-2}{*}{Random Forests Regression} 
& V\_RMSE (m/s) & 2.03E-04 & 1.21E-03 & 2.02E-03 & 6.04E-03 & 1.21E-02 & 1.81E-02 & 2.40E-02 \\
\hline   
\multicolumn{9}{c}{{*}P stands for position, and {*}V  denotes velocity.}
\end{tabular}
}
\end{table}

\begin{table}[ht]
\small
\centering
\caption{RMS error for different ML/DL models under non-recursive approach when using GCRS representation and twelve input parameters (3-D positions, velocities and derived orbital parameters).}
\label{table:Table_7}
\resizebox{\textwidth}{!}{%
\begin{tabular}{ccccccccc}
\hline 
\rowcolor[rgb]{0.753,0.753,0.753}
\multicolumn{4}{c}{\textbf{Data Format: GCRS}}  & \multicolumn{4}{c}{\textbf{Input Parameters: 12}} & \\
\cline{1-9}
\rowcolor[rgb]{0.753,0.753,0.753}
&  & \multicolumn{7}{c}{\textbf{Prediction Interval (seconds)}} \\
\cline{3-9}
\rowcolor[rgb]{0.753,0.753,0.753}
\multirow{-2}{*}{\centering\textbf{Method}} & \multirow{-2}{*}{\centering\textbf{*P/*V}} &\textbf{1} & \textbf{6} & \textbf{10} & \textbf{30} & \textbf{60} & \textbf{90} & \textbf{120} \\
\hline

& P\_RMSE (m) & 8.32E-12 & 3.23E-11 & 8.42E-11 & 2.16E-09 & 1.64E-08 & 5.28E-08 & 1.19E-07 \\
\multirow{-2}{*}{Polynomial Regression} 
& V\_RMSE (m/s) & 8.30E-17 & 1.04E-16 & 2.16E-16 & 6.88E-16 & 3.63E-16 & 6.03E-16 & 6.81E-16 \\

\rowcolor[rgb]{0.753,0.753,0.753}
& P\_RMSE (m) & 8.32E-12 & 6.55E-11 & 2.77E-10 & 7.47E-09 & 5.97E-08 & 2.01E-07 & 4.76E-07 \\
\rowcolor[rgb]{0.753,0.753,0.753}
\multirow{-2}{*}{Linear Regression} 
& V\_RMSE (m/s) & 8.24E-17 & 1.24E-16 & 2.74E-16 & 2.26E-16 & 6.98E-16 & 2.10E-16 & 7.81E-16 \\

& P\_RMSE (m) & 1.98E-04 & 1.74E-04 & 2.11E-04 & 6.32E-04 & 1.25E-03 & 2.75E-03 & 3.07E-03 \\
\multirow{-2}{*}{Set Transformer} 
& V\_RMSE (m/s) & 1.44E-04 & 8.40E-05 & 2.30E-04 & 5.91E-04 & 1.08E-03 & 2.29E-03 & 2.54E-03 \\

\rowcolor[rgb]{0.753,0.753,0.753}
& P\_RMSE (m) & 2.20E-04 & 1.32E-03 & 2.19E-03 & 6.48E-03 & 1.28E-02 & 1.89E-02 & 2.50E-02 \\
\rowcolor[rgb]{0.753,0.753,0.753}
\multirow{-2}{*}{PLS Regression}
& V\_RMSE (m/s) & 5.89E-05 & 3.52E-04 & 5.86E-04 & 1.74E-03 & 3.44E-03 & 5.11E-03 & 6.76E-03 \\

& P\_RMSE (m) & 2.51E-05 & 1.40E-04 & 2.36E-04 & 7.39E-04 & 1.86E-03 & 3.43E-03 & 6.12E-03 \\
\multirow{-2}{*}{XGBoost Regression} 
& V\_RMSE (m/s) & 2.57E-05 & 1.48E-04 & 2.44E-04 & 7.31E-04 & 1.46E-03 & 2.20E-03 & 2.92E-03 \\

\rowcolor[rgb]{0.753,0.753,0.753}
& P\_RMSE (m) & 1.52E-04 & 9.13E-04 & 1.52E-03 & 4.56E-03 & 9.14E-03 & 1.36E-02 & 1.82E-02 \\
\rowcolor[rgb]{0.753,0.753,0.753}
\multirow{-2}{*}{Decision Trees} 
& V\_RMSE (m/s) & 1.51E-04 & 9.08E-04 & 1.52E-03 & 4.55E-03 & 9.06E-03 & 1.36E-02 & 1.82E-02 \\

& P\_RMSE (m) & 2.06E-04 & 1.24E-03 & 2.06E-03 & 6.17E-03 & 1.23E-02 & 1.85E-02 & 2.45E-02 \\
\multirow{-2}{*}{Random Forests Regression} 
& V\_RMSE (m/s) & 2.06E-04 & 1.23E-03 & 2.05E-03 & 6.15E-03 & 1.23E-02 & 1.84E-02 & 2.45E-02 \\
\hline
\multicolumn{9}{c}{{*}P stands for position, and {*}V  denotes velocity.}
\end{tabular}
}
\end{table}

\end{document}